\documentclass{article}

\usepackage{arxiv}

\usepackage{amsmath}

\usepackage{amssymb,amsmath,amsthm}
\usepackage{multirow}
\usepackage{latexsym}
\usepackage{epsfig}
\usepackage{graphicx}
\usepackage{epstopdf}
\usepackage[usenames]{color}

\usepackage{array}
\usepackage{natbib}
\usepackage{amsthm}
\usepackage{rotating}
\usepackage{multirow}
\usepackage{bbold}
\usepackage{verbatim}
\usepackage{enumitem}  % for using alphabetical numbering within enumerate environment
\usepackage{outlines}
\usepackage[colorlinks=true,linkcolor=blue,citecolor=blue]{hyperref}	% write links and citations in color
\usepackage{changepage}  % for adjustwidth
\usepackage{longtable}  % for longtable to split table to multiplepages
\usepackage{pdflscape}  % for landscape environ begin{landscape}
\usepackage{multicol}  % to write in columned pages
\usepackage{xtab}
\usepackage{algorithm}
\usepackage{algorithmic}
\usepackage{physics}   
\usepackage{booktabs}
\usepackage{tabularx}
\usepackage{threeparttable}
\usepackage{adjustbox}
\usepackage{xcolor}
\usepackage{tikz}
\usepackage{pgfplots}
\usepackage{float}

\newtheorem{theorem}{Theorem}

\title{Latent-Class Additive Hazards Regression for Competing Risks}

\newif\ifuniqueAffiliation
\uniqueAffiliationtrue

\ifuniqueAffiliation % Standard variant of author block
\author{ \href{https://orcid.org/0000-0003-4814-7602}{\includegraphics[scale=0.06]{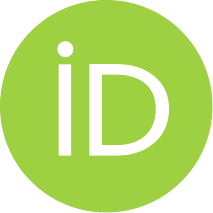}\hspace{1mm}Nilotpal~Sanyal\thanks{Corresponding author}} \\
	Department of Mathematical Sciences\\
	The University of Texas at El Paso\\
	El Paso, TX 79968\\
	\texttt{nsanyal@utep.edu} \\
	\And
	\href{https://orcid.org/0009-0009-4633-6857}{\includegraphics[scale=0.06]{orcid.pdf}\hspace{1mm}Paul M.~Djangang} \\
	Department of Mathematical Sciences\\
	The University of Texas at El Paso\\
	El Paso, TX 79968\\
	\texttt{pmdjangang@miners.utep.edu} 
}
\else
\usepackage{authblk}

\newbox{\orcid}\sbox{\orcid}{\includegraphics[scale=0.06]{orcid.pdf}} 
\author[1]{%
	\href{https://orcid.org/0000-0000-0000-0000}{\usebox{\orcid}\hspace{1mm}David S.~Hippocampus\thanks{\texttt{hippo@cs.cranberry-lemon.edu}}}%
}
\author[1,2]{%
	\href{https://orcid.org/0000-0000-0000-0000}{\usebox{\orcid}\hspace{1mm}Elias D.~Striatum\thanks{\texttt{stariate@ee.mount-sheikh.edu}}}%
}
\affil[1]{Department of Computer Science, Cranberry-Lemon University, Pittsburgh, PA 15213}
\affil[2]{Department of Electrical Engineering, Mount-Sheikh University, Santa Narimana, Levand}
\fi

\renewcommand{\headeright}{} %Technical Report
\renewcommand{\undertitle}{} %Technical Report
\renewcommand{\shorttitle}{Latent-Class Additive Hazards Regression for Competing Risks}

\hypersetup{
pdftitle={Latent-Class Additive Hazards Regression for Competing Risks},
pdfsubject={MSC 62N02, MSC 62N01, MSC 62H30, MSC 62F12},
pdfauthor={Nilotpal~Sanyal},
pdfkeywords={additive hazards, competing risks, latent-class regression, expectation–maximization algorithm, cumulative incidence},
}

\begin{document}
\maketitle

\begin{abstract}
Unobserved heterogeneity in competing-risks data may lead to differences in event rates and covariate effects across latent subgroups. We propose a latent-class additive hazards model that decomposes each cause-specific hazard into a time-dependent baseline component, an additive class-specific shift shared across causes, and covariate effects that vary across classes and causes. Latent-class membership probabilities are modeled through multinomial logistic regression. We develop a constrained expectation–maximization algorithm that profiles out the piecewise-constant baseline hazard parameters. Under suitable regularity conditions, we establish model identifiability up to label permutation, strong consistency, and asymptotic normality of the maximum likelihood estimator for a fixed number of classes and a fixed baseline grid. The framework facilitates class-specific and population-level risk prediction, with uncertainty quantified through subject-level bootstrap resampling. Five simulation studies demonstrate improvements in estimation accuracy with increasing sample size, the relative robustness of population-level risk predictions, and the importance of class separation for recovering the underlying latent structure and quantifying uncertainty. An application to melanoma survival data illustrates heterogeneous covariate associations and cumulative incidence profiles across latent classes. The proposed framework offers a theoretically grounded and interpretable approach to characterizing population heterogeneity in competing-risks data on the additive hazard scale.
\end{abstract}


In competing-risks analysis, individuals may differ not only in their susceptibility to different event types but also in the manner in which covariates influence the corresponding event rates. Such heterogeneity may persist even after accounting for observed characteristics, and a regression model that assumes a common set of covariate effects across the population may obscure important differences between subgroups. In this paper, we propose a latent-class additive hazards (LC--AH) model for competing-risks data that characterizes this heterogeneity on the additive hazard scale. The distinctive feature of the model is its decomposition of each cause-specific hazard into a time-dependent baseline component, a latent-class shift shared across causes, and covariate effects that vary with both class and cause. We model class-membership probabilities as functions of observed covariates and develop a likelihood-based estimation procedure that profiles out the piecewise-constant baseline components within an expectation--maximization (EM) algorithm. The resulting framework allows joint estimation of latent-class structure and class-specific event processes, as well as prediction of competing-event probabilities when class membership is unknown. For a fixed number of classes and a fixed baseline grid, we establish sufficient conditions for model identifiability and, under additional regularity conditions, strong consistency and asymptotic normality of global likelihood maximizers.

Competing risks arise when the occurrence of one event precludes the occurrence of another event of interest. For example, in studies of cancer survival, death attributable to cancer and death from other causes are mutually exclusive outcomes. Cause-specific hazards describe the instantaneous rates of occurrence of the respective event types among individuals who remain event-free, whereas the cumulative incidence function (CIF) provides the probability of experiencing a particular event type by a specified time. Two well-established approaches to regression with competing risks are modeling the cause-specific hazards \citep{prentice_et_al_1978} and modeling the subdistribution hazard associated with a particular CIF \citep{fine_gray_1999}. The former is especially useful when the objective is to characterize covariate associations with the individual event processes and provides a coherent basis for deriving the CIFs jointly. We adopt the cause-specific formulation because our interest lies in how the rates of different events and their covariate associations vary across unobserved subgroups.

Much of the literature on hazard regression is based on multiplicative models, in which covariate effects are expressed as hazard ratios. An alternative is the additive hazards formulation introduced by \citet{aalen_1980,aalen_1989}. Whereas Aalen's model allows the regression coefficients to vary over time, the semiparametric formulation of \citet{lin_ying_1994} combines an unspecified baseline hazard with time-constant additive covariate effects. Under the latter formulation, a regression coefficient represents the difference in the instantaneous event rate associated with a unit change in a covariate, holding the other covariates fixed. The interpretation is particularly useful when differences in event rates, rather than their ratios, are of scientific interest. Moreover, constant additive effects need not imply proportional hazards when the baseline hazard varies over time. Additive regression has been extended to the competing-risks setting, including estimation of CIFs and their confidence bands \citep{shen_cheng_1999}, regression for case-cohort designs \citep{sun_et_al_2004}, and additive subdistribution hazards regression \citep{wogu_et_al_2023}. These developments establish the utility of additive models for competing-risks analysis, but do not explicitly address latent-class-specific differences in covariate effects in the manner considered here.

A separate line of research uses finite mixtures to account for unobserved heterogeneity in survival distributions. In an early contribution to competing-risks regression, \citet{larson_dinse_1985} modeled the joint distribution of failure time and failure type through a mixture with covariate-dependent probabilities of the eventual failure types and piecewise-exponential conditional survival distributions. In contrast to mixing over failure types, latent-class models introduce unobserved subgroups within each of which several types of events may occur. \citet{rowley_et_al_2017} developed a latent-class model for competing risks based on class-specific proportional hazards, with class proportions treated as independent of covariates in their analysis. \citet{fei_et_al_2023} studied the association between latent classes derived from a separate phenotype and competing-risks outcomes. More recently, \citet{fei_et_al_2024} proposed a latent-class proportional hazards regression model allowing both baseline hazards and covariate effects to vary across classes. These contributions demonstrate the importance of accounting for unobserved group structure, but motivate a complementary formulation in which heterogeneity in competing-event rates is characterized through additive, rather than multiplicative, effects.

Our proposed model draws together these strands of research. Rather than treating latent heterogeneity solely as a difference in baseline risk, we allow the association between a covariate and a specific event rate to depend on latent-class membership. The common class shift and cause- and class-specific slope modifications provide a structured representation of heterogeneity without requiring a separate unrestricted baseline function for every class--cause combination. Covariates that influence class membership may differ from, or overlap with, those that influence the event processes. This distinction separates associations with the probabilities of belonging to a latent class from associations with the cause-specific hazards conditional on class. Importantly, the additive hazard contrasts describe differences in instantaneous rates, while absolute event probabilities are obtained through the CIFs. Class-specific CIFs characterize the fitted risk profiles of the latent subgroups, and mixture CIFs average over the uncertainty in class membership using the covariate-dependent class probabilities.

From an estimation perspective, the latent-class structure leads to a mixture likelihood, while the additive hazard specification requires explicit attention to the positivity of the fitted hazards. We adapt the EM principle \citep{dempster_et_al_1977} by separating the weighted multinomial logistic regression for class membership from the event-process estimation and profiling the baseline hazard levels within the M-step. We impose positivity constraints over the observed exposure intervals and obtain class-specific and mixture survival and cumulative incidence functions from the fitted model. We also consider a subject-level bootstrap procedure for quantifying uncertainty after aligning the latent-class labels across refits. Because a satisfactory representation of the observed event distribution need not imply accurate recovery of the latent structure, we evaluate parameter estimation, class recovery, class-count selection, prediction, and uncertainty quantification separately. These distinctions are examined in five simulation studies and illustrated using a melanoma survival dataset with death from melanoma and death from other causes as competing events.

The remainder of the paper is organized as follows. Section~\ref{sec:methods} introduces the LC--AH model, estimation, prediction, and bootstrap inference. Section~\ref{sec:theory} establishes identifiability and asymptotic properties, with proofs in Appendix~\ref{app:theory}. Section~\ref{sec:simulation} presents the simulation designs and results. Section~\ref{sec:melanoma} illustrates the methodology through an analysis of melanoma data. Section~\ref{sec:conclusion} concludes with a discussion of the findings, limitations, and directions for further research.

%%%
\section{Latent-class additive hazards model}
\label{sec:methods}

\subsection{Notation and observed data}
\label{sec:notation}
Consider $N$ independent subjects who may experience one of $K$ mutually exclusive event types. Let $T_{ik}$ denote the latent time to event type $k$ for subject $i$, $T_i=\min_{1\leq k\leq K}T_{ik}$ the first event time, and $J_i\in\{1,\ldots,K\}$ its cause. Let $C_i$ be the right-censoring time. The observed follow-up time is $\widetilde T_i=\min(T_i,C_i)$. We define $\delta_{ik}=I(T_i\leq C_i,J_i=k)$ and $\delta_i=\sum_{k=1}^K\delta_{ik}$, so that $\delta_i=1$ indicates an observed event and $\delta_i=0$ indicates censoring. For an uncensored subject, $k(i)$ denotes the observed event type.

Each subject belongs to one of $L$ unobserved classes. Specifically, $\xi_{il}=I(G_i=l)$, where $G_i\in\{1,\ldots,L\}$ and $\sum_{l=1}^L\xi_{il}=1$. Let $\mathbf{x}_i\in\mathbb{R}^q$ contain the time-independent predictors of class membership and let $\mathbf{z}_i\in\mathbb{R}^{p_z}$ contain the predictors of event occurrence. These sets of covariates may overlap. We assume that $C_i$ is conditionally independent of $(T_i,J_i,G_i)$ given $(\mathbf{x}_i,\mathbf{z}_i)$. We write $\widetilde{\mathbf{x}}_i=(1,\mathbf{x}_i^\top)^\top$ and do not include an intercept or another constant column in $\mathbf{z}_i$. The observed data are $\mathcal O=\{\mathcal O_i:i=1,\ldots,N\}$, with $\mathcal O_i=(\widetilde T_i,\delta_{i1},\ldots,\delta_{iK},\mathbf{x}_i,\mathbf{z}_i)$.

\subsection{Latent-class membership model}
\label{sec:membership}
Conditional on the observed covariates, the class indicators have a multinomial distribution with one trial and class probabilities $\pi_{il}=\Pr(G_i=l\mid\mathbf{x}_i,\mathbf{z}_i)=\Pr(G_i=l\mid\mathbf{x}_i)$. We use the multinomial logistic model
\begin{equation}
\pi_{il}(\boldsymbol\alpha)=
\frac{\exp(\boldsymbol\alpha_l^\top\widetilde{\mathbf{x}}_i)}
{\sum_{h=1}^L\exp(\boldsymbol\alpha_h^\top\widetilde{\mathbf{x}}_i)},
\qquad l=1,\ldots,L,
\label{eq:membership}
\end{equation}
where $\boldsymbol\alpha_l\in\mathbb R^{q+1}$ and $\boldsymbol\alpha_1=\mathbf 0$ identifies class 1 as the reference. Thus, $\boldsymbol\alpha_l$ represents the log-odds contrast between class $l$ and class 1. The class labels remain interchangeable in the mixture likelihood. Comparisons of class-indexed parameter estimates therefore require both label alignment and the corresponding change of reference class described in Appendix~\ref{app:identifiability}.

\subsection{Cause-specific additive hazards}
\label{sec:hazard-model}
Conditional on $G_i=l$ and the observed covariates, we specify the cause-specific hazard as follows, suppressing the conditioning on $(\mathbf{x}_i,\mathbf{z}_i)$ in the notation:
\begin{equation}
\lambda_{ik}(t\mid G_i=l)=\lambda_{0k}(t)+a_l+
\left(\boldsymbol\beta_{k1}+\boldsymbol\gamma_{kl}\right)^\top\mathbf{z}_i,
\qquad k=1,\ldots,K,\quad l=1,\ldots,L,
\label{eq:hazard}
\end{equation}
with $a_1=0$ and $\boldsymbol\gamma_{k1}=\mathbf 0$. Here, $\lambda_{0k}(t)$ is the cause-$k$ baseline component for the reference class, $\boldsymbol\beta_{k1}$ is the corresponding covariate-effect vector, $a_l$ is the additive class-$l$ shift relative to class 1, and $\boldsymbol\gamma_{kl}$ is the class-$l$ modification of the cause-$k$ covariate effects. Importantly, each $a_l$ is shared across causes, whereas the slope modification $\boldsymbol\gamma_{kl}$ depends on both class and cause. In particular, the reference-class hazard is $\lambda_{0k}(t)+\boldsymbol\beta_{k1}^\top\mathbf{z}_i$.

For compact notation, define
\begin{align}
\boldsymbol\eta_k
&=\bigl(\boldsymbol\beta_{k1}^\top,a_2,\boldsymbol\gamma_{k2}^\top,
\ldots,a_L,\boldsymbol\gamma_{kL}^\top\bigr)^\top,\notag\\
\mathbf w_i^l
&=\bigl(\mathbf z_i^\top,I(l=2),I(l=2)\mathbf z_i^\top,
\ldots,I(l=L),I(l=L)\mathbf z_i^\top\bigr)^\top.
\label{eq:hazard-design}
\end{align}
Each $\boldsymbol\eta_k$ has $p_z+(L-1)(p_z+1)$ entries, with the $a_l$ entries constrained to be identical across causes. Equation~\eqref{eq:hazard} can then be written as
\begin{equation}
\lambda_{ik}(t\mid G_i=l)=\lambda_{0k}(t)+\boldsymbol\eta_k^\top\mathbf w_i^l.
\label{eq:hazard-compact}
\end{equation}
The corresponding cumulative cause-specific hazard is
\begin{equation}
\Lambda_{ik}(t\mid G_i=l)=\Lambda_{0k}(t)
+t\,\boldsymbol\eta_k^\top\mathbf w_i^l,
\qquad \Lambda_{0k}(t)=\int_0^t\lambda_{0k}(u)\,du.
\label{eq:cumulative-hazard}
\end{equation}

Following the piecewise-exponential approach of \citet{larson_dinse_1985}, we approximate each baseline component by a piecewise-constant function on $0=t_0<t_1<\cdots<t_m$, where the last cut point is no smaller than the largest observed follow-up time. Specifically,
\begin{equation}
\lambda_{0k}(t)=h_{0k,r},\qquad t\in(t_{r-1},t_r],
\quad r=1,\ldots,m.
\label{eq:piecewise-baseline}
\end{equation}
The cut points may be specified in advance. When they are not supplied, the implementation forms a grid from zero, the distinct observed event times, and the largest observed follow-up time. The theoretical results in Section~\ref{sec:theory} apply to a fixed, known grid. Writing
\begin{equation}
a_{ir}=\bigl[\min\{\widetilde T_i,t_r\}-t_{r-1}\bigr]_+,
\quad [v]_+=\max(v,0),
\qquad
\Lambda_{0k}(\widetilde T_i)=\sum_{r=1}^m h_{0k,r}a_{ir},
\label{eq:exposure}
\end{equation}
we let $r(i)$ be the interval containing $\widetilde T_i$ and obtain
\begin{equation}
\lambda_{ik}(\widetilde T_i\mid G_i=l)
=h_{0k,r(i)}+\boldsymbol\eta_k^\top\mathbf w_i^l.
\label{eq:event-hazard}
\end{equation}
The fitted cause-specific hazards are required to be at least a small numerical threshold $\epsilon>0$ for every subject--class--cause--interval combination with $a_{ir}>0$. This constraint ensures positivity of the fitted hazards over the observed exposure intervals. The baseline components $h_{0k,r}$ are not separately constrained to be nonnegative. The exposure-based constraints do not guarantee nonnegative hazards over arbitrary new covariate profiles or intervals without observed exposure.

\subsection{Observed- and complete-data likelihoods}
\label{sec:likelihood}
Under the conditional independent-censoring assumption of Section~\ref{sec:notation}, the censoring factors are common to all latent classes and can be omitted from the likelihood for the model parameters. The remaining class-conditional contribution of subject $i$ is
\begin{equation}
 f_{il}(\boldsymbol\eta,\mathbf h_0)=
 \left\{\prod_{k=1}^K
 \lambda_{ik}(\widetilde T_i\mid G_i=l)^{\delta_{ik}}\right\}
 \exp\left\{-\sum_{k=1}^K\Lambda_{ik}(\widetilde T_i\mid G_i=l)\right\}.
\label{eq:class-likelihood}
\end{equation}
Consequently, the observed-data likelihood is the finite mixture
\begin{equation}
L(\boldsymbol\eta,\boldsymbol\alpha,\mathbf h_0;\mathcal O)
=\prod_{i=1}^N\left\{\sum_{l=1}^L
\pi_{il}(\boldsymbol\alpha)f_{il}(\boldsymbol\eta,\mathbf h_0)\right\}.
\label{eq:observed-likelihood}
\end{equation}
For an observed event of cause $k(i)$, the factor in braces in~\eqref{eq:class-likelihood} is the cause-specific hazard at the event time. For a censored observation, $\delta_{ik}=0$ for every cause, so only the survival factor remains.

Treating $\boldsymbol\xi=\{\xi_{il}\}$ as observed gives the complete-data log-likelihood
\begin{align}
\ell_c(\boldsymbol\eta,\boldsymbol\alpha,\mathbf h_0)
=\sum_{i=1}^N\sum_{l=1}^L\xi_{il}\Bigg[
&\sum_{k=1}^K\delta_{ik}
\log\bigl\{h_{0k,r(i)}+\boldsymbol\eta_k^\top\mathbf w_i^l\bigr\}\notag\\
&-\sum_{k=1}^K\left\{\sum_{r=1}^m h_{0k,r}a_{ir}
+\widetilde T_i\boldsymbol\eta_k^\top\mathbf w_i^l\right\}
+\log\pi_{il}(\boldsymbol\alpha)\Bigg].
\label{eq:complete-loglik}
\end{align}
The conditional class assignments are not observed, so direct maximization of~\eqref{eq:observed-likelihood} is generally inconvenient. We use an expectation--maximization (EM) algorithm that alternates between estimating the class-membership probabilities and maximizing the corresponding expected complete-data log-likelihood.

\subsection{Estimation by the EM algorithm}
\label{sec:em}
Let $\boldsymbol\theta=(\boldsymbol\eta,\boldsymbol\alpha,\mathbf h_0)$, where $\mathbf h_0=\{h_{0k,r}\}$. In the free parameter coordinates, the nominal number of scalar parameters is
\begin{equation}
d=Km+Kp_z+(L-1)(1+Kp_z)+(L-1)(q+1).
\label{eq:parameter-count}
\end{equation}
This count includes the baseline levels and counts the shared shifts $a_l$ only once. Let $\boldsymbol\theta^{(h)}$ denote the current estimate. The EM objective at iteration $h$ is
\begin{equation}
Q(\boldsymbol\theta\mid\boldsymbol\theta^{(h)})
=\mathbb E_{\boldsymbol\theta^{(h)}}
\{\ell_c(\boldsymbol\theta)\mid\mathcal O\}.
\label{eq:Q-def}
\end{equation}

\paragraph{E-step.}
The posterior probability of membership in class $l$ is
\begin{equation}
\widehat\xi_{il}^{(h)}=
\Pr(G_i=l\mid\mathcal O_i;\boldsymbol\theta^{(h)})
=\frac{\pi_{il}(\boldsymbol\alpha^{(h)})
 f_{il}(\boldsymbol\eta^{(h)},\mathbf h_0^{(h)})}
{\sum_{g=1}^L\pi_{ig}(\boldsymbol\alpha^{(h)})
 f_{ig}(\boldsymbol\eta^{(h)},\mathbf h_0^{(h)})}.
\label{eq:E-step}
\end{equation}
The E-step replaces $\xi_{il}$ with $\widehat\xi_{il}^{(h)}$ in~\eqref{eq:complete-loglik}. For numerical stability, the probabilities in~\eqref{eq:E-step} can be evaluated on the log scale using the log-sum-exp identity.

\paragraph{M-step: profiling the baseline components.}
We maximize~\eqref{eq:Q-def} with respect to the class-membership and event-process parameters. To eliminate the baseline levels from the event-process optimization, we first profile $\mathbf h_0$ for fixed $\boldsymbol\eta$. The terms involving a particular level $h_{0k,r}$ are
\begin{align}
Q_{kr}(h_{0k,r};\boldsymbol\eta)
={}&\sum_{\substack{i:\,\delta_{ik}=1\\ r(i)=r}}\sum_{l=1}^L
\widehat\xi_{il}^{(h)}
\log\bigl(h_{0k,r}+\boldsymbol\eta_k^\top\mathbf w_i^l\bigr)
-h_{0k,r}\sum_{i=1}^N\sum_{l=1}^L
\widehat\xi_{il}^{(h)}a_{ir}.
\label{eq:baseline-objective}
\end{align}
Its first and second derivatives are
\begin{align}
\frac{\partial Q_{kr}}{\partial h_{0k,r}}
&=\sum_{\substack{i:\,\delta_{ik}=1\\ r(i)=r}}\sum_{l=1}^L
\frac{\widehat\xi_{il}^{(h)}}
{h_{0k,r}+\boldsymbol\eta_k^\top\mathbf w_i^l}
-\sum_{i=1}^N\sum_{l=1}^L\widehat\xi_{il}^{(h)}a_{ir},\notag\\
\frac{\partial^2 Q_{kr}}{\partial h_{0k,r}^2}
&=-\sum_{\substack{i:\,\delta_{ik}=1\\ r(i)=r}}\sum_{l=1}^L
\frac{\widehat\xi_{il}^{(h)}}
{\bigl(h_{0k,r}+\boldsymbol\eta_k^\top\mathbf w_i^l\bigr)^2}\leq0.
\label{eq:baseline-score}
\end{align}
Thus, the baseline objective is concave, and it is strictly concave when the interval contains an observed event of the relevant cause with positive posterior weight. Subject to the hazard-positivity constraint, its maximizer $\widehat h_{0k,r}(\boldsymbol\eta)$ is obtained by solving the score equation when the score at the feasible lower bound is positive. Otherwise, the lower bound maximizes the objective. A bracketed scalar root-finding method is used where a root is needed. If an interval has no observed follow-up, its baseline level is set to $\epsilon$ as a numerical convention.

Substituting the profiled baseline levels yields the profile expected log-likelihood
\begin{equation}
Q_{\mathrm{PL}}(\boldsymbol\eta,\boldsymbol\alpha)
=Q\{\boldsymbol\eta,\boldsymbol\alpha,
\widehat{\mathbf h}_0(\boldsymbol\eta)\mid\boldsymbol\theta^{(h)}\}.
\label{eq:profile-Q}
\end{equation}
The dependence of $\widehat{\mathbf h}_0$ on $\boldsymbol\eta$ is retained during event-parameter optimization.

\paragraph{M-step: updating the class-membership parameters.}
The membership component separates from the event-process component:
\begin{equation}
Q_\alpha(\boldsymbol\alpha)
=\sum_{i=1}^N\sum_{l=1}^L
\widehat\xi_{il}^{(h)}\log\pi_{il}(\boldsymbol\alpha),
\qquad \boldsymbol\alpha_1=\mathbf 0.
\label{eq:membership-Q}
\end{equation}
This is a concave weighted multinomial-logistic-regression objective. For $l,g>1$, its gradient and Hessian blocks are
\begin{align}
\nabla_{\boldsymbol\alpha_l}Q_\alpha
&=\sum_{i=1}^N\{\widehat\xi_{il}^{(h)}-\pi_{il}(\boldsymbol\alpha)\}
\widetilde{\mathbf x}_i,\notag\\
\nabla^2_{\boldsymbol\alpha_l,\boldsymbol\alpha_g}Q_\alpha
&=-\sum_{i=1}^N\pi_{il}(\boldsymbol\alpha)
\bigl\{I(l=g)-\pi_{ig}(\boldsymbol\alpha)\bigr\}
\widetilde{\mathbf x}_i\widetilde{\mathbf x}_i^\top.
\label{eq:membership-derivatives}
\end{align}
The coefficient update is computed using BFGS optimization.

\paragraph{M-step: updating the event-process parameters.}
The event parameters are updated jointly by maximizing
\begin{align}
Q_{H,\mathrm{PL}}(\boldsymbol\eta)
=\sum_{i=1}^N\sum_{l=1}^L\widehat\xi_{il}^{(h)}
\Bigg[&\sum_{k=1}^K\delta_{ik}
\log\bigl\{\widehat h_{0k,r(i)}(\boldsymbol\eta)
+\boldsymbol\eta_k^\top\mathbf w_i^l\bigr\}\notag\\
&-\sum_{k=1}^K\left\{\sum_{r=1}^m
\widehat h_{0k,r}(\boldsymbol\eta)a_{ir}
+\widetilde T_i\boldsymbol\eta_k^\top\mathbf w_i^l\right\}\Bigg],
\label{eq:event-profile-Q}
\end{align}
with the shared $a_l$ parameters updated as common coefficients across all causes. The implementation uses BFGS with the fitted-hazard positivity constraints enforced during optimization. The membership and event-process updates together constitute the M-step.

After each EM iteration, the observed-data log-likelihood in~\eqref{eq:observed-likelihood} is reevaluated. Iteration terminates when
\begin{equation}
\bigl|\ell^{(h+1)}-\ell^{(h)}\bigr|
\leq \mathrm{tol}\,\bigl\{1+|\ell^{(h)}|\bigr\},
\label{eq:convergence}
\end{equation}
or when a prescribed maximum number of iterations is reached. Because mixture likelihoods may have multiple local maxima, fitting from several initial values is advisable. The simulation protocol below specifies the restart procedure. The results of Section~\ref{sec:theory} concern global likelihood maximizers on the stipulated parameter sets and do not guarantee that the numerical procedure attains such a maximizer.

\subsection{Survival, cumulative incidence, and prediction}
\label{sec:predictions}
For a subject in class $l$ with event covariates $\mathbf z$, the all-cause survival function and the cause-$k$ cumulative-incidence function (CIF) are
\begin{equation}
S_l(t\mid\mathbf z)=
\exp\left\{-\sum_{j=1}^K\Lambda_{jl}(t\mid\mathbf z)\right\},
\qquad
F_{kl}(t\mid\mathbf z)=\int_0^t
S_l(u\mid\mathbf z)\lambda_{kl}(u\mid\mathbf z)\,du.
\label{eq:class-predictions}
\end{equation}
Writing $\pi_l(\mathbf x)$ for the membership probability at $\mathbf x$, the marginal survival and CIF are obtained by averaging over latent classes:
\begin{equation}
S^{\mathrm{mix}}(t\mid\mathbf x,\mathbf z)
=\sum_{l=1}^L\pi_l(\mathbf x)S_l(t\mid\mathbf z),
\qquad
F_k^{\mathrm{mix}}(t\mid\mathbf x,\mathbf z)
=\sum_{l=1}^L\pi_l(\mathbf x)F_{kl}(t\mid\mathbf z).
\label{eq:mixture-predictions}
\end{equation}
For completeness, the marginal cause-specific hazard of this survival mixture is
\begin{equation}
\lambda_k^{\mathrm{marg}}(t\mid\mathbf x,\mathbf z)
=\frac{\sum_{l=1}^L\pi_l(\mathbf x)S_l(t\mid\mathbf z)
\lambda_{kl}(t\mid\mathbf z)}
{\sum_{l=1}^L\pi_l(\mathbf x)S_l(t\mid\mathbf z)}.
\label{eq:marginal-hazard}
\end{equation}
We also consider the class-probability-weighted hazard summary
\begin{equation}
\overline\lambda_k(t\mid\mathbf x,\mathbf z)
=\sum_{l=1}^L\pi_l(\mathbf x)\lambda_{kl}(t\mid\mathbf z).
\label{eq:weighted-hazard}
\end{equation}
This last quantity is useful as a summary of class-specific rates but is not, in general, the marginal hazard in~\eqref{eq:marginal-hazard}. All CIFs under the piecewise-constant specification are evaluated by exact integration over the fitted intervals.

\subsection{Bootstrap inference}
\label{sec:bootstrap}
Although Theorem~\ref{thm:asymptotic-normality} establishes a limiting distribution under regular fixed-model conditions, we use the subject-level bootstrap to assess uncertainty in the fitted model. We resample $N$ entire subject records with replacement and refit the model to each bootstrap sample with the original class count, cause count, cut-point grid, preprocessing, and optimization controls. The original fit supplies the starting values. Let $\mathcal S$ denote the set of successful bootstrap fits and $B_s=|\mathcal S|$. After aligning the class labels of each bootstrap fit with those of the original fit, the bootstrap standard error of a parameter $\theta_j$ is
\begin{equation}
\widehat{\operatorname{se}}_{\mathrm{boot}}(\widehat\theta_j)
=\left\{\frac{1}{B_s-1}\sum_{b\in\mathcal S}
\bigl(\widehat\theta_j^{(b)}-\overline\theta_j^*\bigr)^2
\right\}^{1/2},\qquad
\overline\theta_j^*=\frac{1}{B_s}\sum_{b\in\mathcal S}
\widehat\theta_j^{(b)}.
\label{eq:bootstrap-se}
\end{equation}
A two-sided $100(1-\alpha)\%$ percentile confidence interval uses the empirical $\alpha/2$ and $1-\alpha/2$ quantiles of the successful bootstrap estimates. The alignment minimizes discrepancies in class-specific hazard signatures and class-membership probabilities. For comparisons of parameter estimates, the selected permutation must be accompanied by the reference-class transformation in Appendix~\ref{app:identifiability}. The aligned bootstrap fits may likewise be used to obtain standard errors and percentile intervals for class-specific and mixture predictions. Failed fits are counted and excluded from interval estimation. These intervals condition on the selected number of classes, baseline cut points, and any preprocessing choices that are not repeated within each bootstrap sample.

%%%
\section{Theoretical properties}
\label{sec:theory}
We establish identifiability, strong consistency, and asymptotic normality for the proposed model with fixed $K$, $L$, and known baseline cut points $0=t_0<t_1<\cdots<t_m$. All proofs are given in Appendix~\ref{app:theory}. Let $\mathbf X$, $\mathbf Z$, $T$, $J$, $C$, and $G$ denote the corresponding random variables for a generic subject, with $\widetilde{\mathbf X}=(1,\mathbf X^\top)^\top$ and $\mathcal Z=\operatorname{supp}(\mathbf Z)$. The membership model specifies $\Pr(G=l\mid\mathbf X,\mathbf Z)=\pi_l(\mathbf X)$. Write $\boldsymbol\theta_0$ for the data-generating parameter vector. In this section, $\boldsymbol\theta$ is understood in its $d$ free scalar coordinates, counting each shared shift $a_l$ once and excluding the fixed reference-class coefficients.

\subsection{Identifiability}
\label{sec:identifiability}
Within baseline interval $r$, define the cause-specific and total hazards by
\begin{align}
\lambda_{kl,r}(\mathbf z)
&=h_{0k,r}+a_l+
(\boldsymbol\beta_{k1}+\boldsymbol\gamma_{kl})^\top\mathbf z,
\notag\\
\rho_{lr}(\mathbf z)&=\sum_{k=1}^K\lambda_{kl,r}(\mathbf z).
\label{eq:ident-total-hazard}
\end{align}
The distinguishing feature of this specification for identifiability is that the contrast between total hazards of any two classes is independent of the baseline interval:
\begin{equation}
\rho_{lr}(\mathbf z)-\rho_{gr}(\mathbf z)
=\rho_{l1}(\mathbf z)-\rho_{g1}(\mathbf z).
\label{eq:ident-total-difference}
\end{equation}
Let $\mathcal D=\{\mathbf z:\rho_{l1}(\mathbf z)\ne\rho_{g1}(\mathbf z)\text{ for all }l\ne g\}$ denote the separated covariate profiles at $\boldsymbol\theta_0$.

\begin{theorem}[Identifiability]
\label{thm:identifiability}
Restrict the model in~\eqref{eq:membership} and~\eqref{eq:hazard} to satisfy (A1), and suppose that (A2)--(A4) hold at $\boldsymbol\theta_0$.
\begin{enumerate}
\item[(A1)] Censoring satisfies $C\perp\!\!\!\perp(T,J,G)\mid(\mathbf X,\mathbf Z)$ and $\Pr(C\ge t_m\mid\mathbf X,\mathbf Z)>0$ almost surely. All parameters are finite, the class probabilities are positive, and the cause-specific hazards are nonnegative on the covariate support throughout the modeled follow-up period.

\item[(A2)] The affine functions $\rho_{l1}(\mathbf z)$, $l=1,\ldots,L$, are pairwise distinct as functions of $\mathbf z$.

\item[(A3)] At least one of the following support conditions holds:
\begin{enumerate}
\item[(i)] $\mathcal Z$ contains a nonempty open subset of $\mathbb R^{p_z}$.

\item[(ii)] There exist $p_z+1$ affinely independent profiles $\mathbf z^{(0)},\ldots,\mathbf z^{(p_z)}\in\mathcal Z\cap\mathcal D$ and a common nonzero direction $\mathbf v\in\mathbb R^{p_z}$ such that, for every $j$, at least $L+1$ distinct values of $u$ satisfy $\mathbf z^{(j)}+u\mathbf v\in\mathcal Z\cap\mathcal D$. The directional slopes
\[
\mathbf v^\top\sum_{k=1}^K
(\boldsymbol\beta_{k1}+\boldsymbol\gamma_{kl}),
\qquad l=1,\ldots,L,
\]
are pairwise distinct.
\end{enumerate}

\item[(A4)] The membership covariates have full affine rank on the separated profiles: for any $\mathbf b\in\mathbb R^{q+1}$, $\mathbf b^\top\widetilde{\mathbf X}=0$ almost surely on $\{\mathbf Z\in\mathcal D\}$ implies $\mathbf b=\mathbf 0$.
\end{enumerate}
Then the observed-data distribution identifies the membership probabilities and class-specific cause-specific hazards up to a common permutation of the classes. Under the reference-class constraints, $\boldsymbol\theta$ is uniquely identified after aligning the labels and choosing the same reference class.
\end{theorem}

Condition (A3)(i) covers designs with full-dimensional continuous support, whereas (A3)(ii) allows mixed or sufficiently rich discrete covariate supports. The latter uses distinct total-hazard slopes along a common direction to align class labels across profiles. Neither condition requires the hazard ordering to be fixed across the entire covariate space. These are sufficient, not necessary, conditions. In particular, the theorem does not characterize configurations having identical class-specific total hazard functions.

\subsection{Consistency of the maximum likelihood estimator}
\label{sec:consistency}
Write $\ell_N(\boldsymbol\theta)=\sum_{i=1}^N\ell_i(\boldsymbol\theta)$ for the observed-data log-likelihood criterion in~\eqref{eq:observed-likelihood}. Let $\Theta$ be an ambient parameter set satisfying the reference-class and shared-shift constraints, and let $\Theta_N\subseteq\Theta$ comprise the vectors satisfying the exposure-dependent positivity constraints of Section~\ref{sec:hazard-model},
\[
\lambda_{kl,r}(\mathbf z_i;\boldsymbol\theta)\ge\epsilon
\quad\text{whenever }a_{ir}>0,
\]
for every $i,k,l,r$. Thus, a candidate in $\Theta_N$ need not satisfy positivity outside the observed exposure intervals. Let $\mathcal E_0\subseteq\Theta$ denote the finite set of parameter vectors equivalent to $\boldsymbol\theta_0$ under class relabeling and the corresponding reference-class changes.

\begin{theorem}[Strong consistency]
\label{thm:consistency}
Suppose that Theorem~\ref{thm:identifiability} applies at $\boldsymbol\theta_0$, that the subject records are independent and identically distributed with follow-up administratively truncated at $t_m$, and that:
\begin{enumerate}
\item[(B1)] $\Theta$ is compact, $\boldsymbol\theta_0\in\Theta$, and $\mathcal Z$ is bounded.
\item[(B2)] $\lambda_{kl,r}(\mathbf z;\boldsymbol\theta_0)\ge\epsilon$ for all $\mathbf z\in\mathcal Z$ and every $k,l,r$.
\end{enumerate}
Then any global maximizer $\widehat{\boldsymbol\theta}_N$ of $\ell_N$ over $\Theta_N$ satisfies
\begin{equation}
\inf_{\boldsymbol\theta\in\mathcal E_0}
\|\widehat{\boldsymbol\theta}_N-\boldsymbol\theta\|
\xrightarrow{\mathrm{a.s.}}0
\qquad (N\to\infty).
\label{eq:consistency}
\end{equation}
In particular, after alignment to the true class order and reference class, the estimator converges almost surely to $\boldsymbol\theta_0$.
\end{theorem}

The theorem accommodates the sample-dependent constraints because, as $N$ increases, the exposed covariate profiles become dense in the covariate support for each baseline interval. Consequently, every limit point satisfies the positivity constraints over the entire support.

\subsection{Asymptotic normality of the maximum likelihood estimator}
\label{sec:asymptotic-normality}
Let $\widehat{\boldsymbol\theta}_N^{\mathrm{al}}$ denote the estimator in Theorem~\ref{thm:consistency}, aligned by selecting a nearest element of $\mathcal E_0$ and applying the relabeling and reference-class change that maps that element to $\boldsymbol\theta_0$.

\begin{theorem}[Asymptotic normality]
\label{thm:asymptotic-normality}
Suppose that the assumptions of Theorem~\ref{thm:consistency} hold and, in addition, that:
\begin{enumerate}
\item[(C1)] Every element of $\mathcal E_0$ lies in the interior of $\Theta$ in the free parameter coordinates.
\item[(C2)] The true hazards satisfy
$\inf_{\mathbf z\in\mathcal Z,\,k,l,r}\lambda_{kl,r}(\mathbf z;\boldsymbol\theta_0)>\epsilon$.
\item[(C3)] $\mathbb E_{\boldsymbol\theta_0}\|\widetilde{\mathbf X}\|^2<\infty$.
\end{enumerate}
Then the per-subject Fisher information for the observed data,
\begin{equation}
\mathcal I(\boldsymbol\theta_0)=
\mathbb E_{\boldsymbol\theta_0}\left[
\nabla\ell_i(\boldsymbol\theta_0)
\nabla\ell_i(\boldsymbol\theta_0)^\top
\right]
=-\mathbb E_{\boldsymbol\theta_0}
\{\nabla^2\ell_i(\boldsymbol\theta_0)\},
\label{eq:fisher-information}
\end{equation}
is finite and positive definite, and
\begin{equation}
\sqrt{N}(\widehat{\boldsymbol\theta}_N^{\mathrm{al}}-\boldsymbol\theta_0)
\xrightarrow{d}
\mathcal N_d(\mathbf 0,\mathcal I(\boldsymbol\theta_0)^{-1}).
\label{eq:mle-asymptotic-normality}
\end{equation}
\end{theorem}

If $\Theta$ is invariant under class relabeling and the corresponding reference-class changes, (C1) reduces to the interior-point condition at $\boldsymbol\theta_0$. Notably, nonsingularity of the information is established from the separation and covariate-rank conditions rather than assumed.

Together, the results establish regular large-sample behavior of global likelihood maximizers on the stated compact parameter set for a fixed, identifiable model. They do not guarantee that the EM algorithm attains the global maximum, establish consistency of class-count selection, or cover unknown or increasing baseline grids. Even when the model is identifiable and the information is positive definite, weak class separation can result in uncertain individual class allocation and poorly conditioned information, with consequences for finite-sample inference.

%%%
\section{Simulation studies}
\label{sec:simulation}

\subsection{Design and common settings}
\label{sec:simulation-design}
We designed five simulation studies to examine estimation accuracy, recovery and selection of latent classes, sensitivity to baseline-hazard shape, increasing model complexity, and bootstrap uncertainty quantification. The follow-up horizon was $\tau=5$. Unless stated otherwise, the generating model contained $K=2$ competing causes and $L=2$ latent classes, with balanced class proportions, moderate separation between class-specific hazards, moderate class-membership signal, $p_z=q=2$, and five piecewise-constant baseline intervals. The fitted model used five equal-width intervals on $(0,\tau]$. Each simulation study considered a set of conditions defined by different combinations of the data-generating parameter settings. Table~\ref{tab:simulation-design} summarizes the number of conditions considered in each study and the corresponding number of Monte Carlo replications. The specific settings are described in the following subsections.

\begin{table}[!htbp]
\centering
\caption{Simulation conditions and replications. In Study 3, the four primary conditions use 500 replications each, and the secondary smooth-baseline condition uses 300.}
\label{tab:simulation-design}
\begin{tabular}{@{}lccc@{}}
\toprule
Study & Conditions & Replications & Data sets \\
\midrule
1: Estimation accuracy & 12 & 500 & 6,000 \\
2: Class recovery and selection & 4 & 500 & 2,000 \\
3: Baseline-hazard structure & $4+1$ & $500/300$ & 2,300 \\
4: Model complexity & 6 & 300 & 1,800 \\
5: Bootstrap calibration & 2 & 50 & 100 \\
\bottomrule
\end{tabular}
\end{table}

\subsection{Data-generating mechanism}
\label{sec:simulation-dgm}

\paragraph{Covariates and class assignments.}
For each simulated data set, the entries of the $n\times q$ class-membership covariate matrix were generated independently from a standard normal distribution, after which each column was standardized. The entries of the $n\times p_z$ event-covariate matrix were also generated independently from a standard normal distribution and clipped to $[-2.5,2.5]$. The two covariate matrices were generated independently. Class labels $G_i$ were then sampled according to the multinomial probabilities in~\eqref{eq:membership}. The intercepts of the nonreference class logits were calibrated numerically to match the specified average class proportions.

For $L=2$, the target proportion of class 2 is $0.50$ under the balanced design and $0.30$ under the imbalanced design. For $L=3$, the balanced and imbalanced target proportions are $(0.50,0.30,0.20)$ and $(0.70,0.20,0.10)$, respectively. Class-membership signal strengths are obtained by multiplying a fixed coefficient direction by $0.35$, $0.80$, or $1.50$ for weak, moderate, and strong signals. The direction for the first nonreference class is proportional to $(1,-0.5,0.25,\ldots,0.25)^\top/\sqrt{q}$. When $L=3$, the second class contrast is based on a scaled negative version of the same direction. These choices vary the informativeness of $\mathbf x_i$ without changing the underlying form of the membership model.

\paragraph{Event process.}
Event times were generated from the cause-specific additive hazards in~\eqref{eq:hazard}, using a piecewise-constant baseline on true cut points $0=u_0<u_1<\cdots<u_M=\tau$. For $K=2$, the baseline scales were $(0.060,0.040)$, and for $K=3$ they were $(0.050,0.030,0.025)$. Each scale was multiplied by a prespecified baseline-shape sequence. The constant shape used multiplier 1 throughout, whereas the increasing shape progressed linearly from $0.60$ to $1.40$, and the decreasing shape progressed from $1.40$ to $0.60$. Under the crossing condition, cause 1 followed the increasing sequence and cause 2 the decreasing sequence. The smooth-baseline condition used 50 narrow true intervals, while the fitted model retained five intervals.

The class-specific intercept shifts were $a_l=0.015s(l-1)$ for $l>1$, where the separation multiplier $s$ was $0.5$, $1.0$, or $2.0$ for weak, moderate, or strong hazard separation. Cause-specific reference-class slope coefficients had alternating signs, geometrically decreasing magnitudes, and overall scale $0.003$. The class-specific slope modifications had overall scale $0.0015s$. All coefficient choices ensured that the generating cause-specific hazards were strictly positive over the supported event-covariate range.

\paragraph{Event times and censoring.}
Event times were generated by inversion of the cumulative all-cause hazard. Independently for each subject, we drew $E_i\sim\operatorname{Exponential}(1)$ and proceeded sequentially through the true intervals. In interval $r$, let $\Delta_r=u_r-u_{r-1}$ and $\lambda_{i\cdot G_i r}=\sum_{k=1}^K\lambda_{ik}(t\mid G_i)$, which is constant within that interval. If the remaining exponential threshold satisfied $E_i^{\mathrm{rem}}\leq\lambda_{i\cdot G_i r}\Delta_r$, the event time was
\begin{equation}
T_i=u_{r-1}+\frac{E_i^{\mathrm{rem}}}{\lambda_{i\cdot G_i r}}.
\label{eq:simulate-event-time}
\end{equation}
The cause was sampled with probabilities proportional to the cause-specific rates in that interval. Otherwise, $\lambda_{i\cdot G_i r}\Delta_r$ was subtracted from the remaining threshold, and the algorithm advanced to the next interval. A subject with no event by $\tau$ was considered administratively censored.

For a specified target random-censoring probability $c$, we calibrated the exponential censoring rate $\nu$ from the generated event times by solving
\begin{equation}
\frac{1}{n}\sum_{i=1}^n\left[1-\exp\bigl\{-\nu\min(T_i,\tau)\bigr\}\right]=c.
\label{eq:censor-calibration}
\end{equation}
Conditional on the generated event times and calibrated rate, we drew random censoring times independently from $C_i\sim\operatorname{Exponential}(\nu)$. The observed time is $\widetilde T_i=\min(T_i,C_i,\tau)$. For simulation recording, define $D_i=k$ when an event of cause $k$ is observed by both $C_i$ and $\tau$, and $D_i=0$ otherwise. The event indicators in Section~\ref{sec:notation} are then $\delta_{ik}=I(D_i=k)$ and $\delta_i=I(D_i>0)$. Thus, random and administrative censoring are treated identically in the fitted likelihood. The sample-level standardization and calibration described above distinguish this finite-sample simulation design from the i.i.d. sampling assumptions used in Section~\ref{sec:theory}. The simulations evaluate empirical performance rather than directly verify the asymptotic results.

\subsection{Study-specific designs}
\label{sec:simulation-studies}

\paragraph{Study 1: estimation accuracy.}
The primary estimation study crossed $n\in\{200,500,1000\}$, target random-censoring probability $c\in\{0.20,0.50\}$, and weak versus strong hazard separation, giving 12 conditions. We fixed both causes and classes at $K=L=2$, with balanced class proportions, moderate membership signal, and five true and fitted baseline intervals. This design assessed changes in estimation and prediction accuracy, class recovery, and convergence as sample size, censoring, and separation vary.

\paragraph{Study 2: class recovery and model selection.}
With $n=500$, $c=0.20$, moderate hazard separation, and $K=L=2$ in the generating model, this study crossed balanced versus imbalanced class proportions with weak versus strong membership signal. We fitted models with one, two, and three classes to each dataset. The one-class model ignores latent heterogeneity, while the competing two- and three-class models allow evaluation of model-selection criteria. This study assessed recovery of the known classes and selection of the true class count $L=2$.

\paragraph{Study 3: baseline-hazard shape and misspecification.}
Using $n=500$, $c=0.20$, moderate hazard separation, $K=L=2$, and moderate membership signal, the four primary conditions considered constant, increasing, decreasing, and crossing cause-specific baselines. These conditions used five intervals in both the generating and fitted models. A secondary condition used a smooth true baseline approximated with 50 generating intervals but fitted with only five intervals, allowing assessment of approximation error under baseline misspecification.

\paragraph{Study 4: model complexity.}
In this study, we crossed $(K,L)\in\{(2,2),(3,2),(2,3)\}$ with low and moderate covariate dimensions, $(p_z,q)=(2,2)$ and $(p_z,q)=(5,3)$. The remaining settings were $n=500$, $c=0.20$, moderate hazard separation, balanced class proportions, moderate membership signal, and constant baseline hazards. These six conditions examined the effects of additional competing causes, latent classes, and predictors on estimation, prediction, classification, and numerical stability.

\paragraph{Study 5: bootstrap uncertainty.}
This study evaluates the performance of bootstrap-based uncertainty quantification under two settings representing regular and less favorable estimation conditions. The regular setting has $n=500$, $c=0.20$, moderate hazard separation, balanced classes, and moderate membership signal. The second setting combines a smaller sample size ($n=200$) with heavier censoring ($c=0.50$), weak hazard separation, balanced classes, and weak membership signal. For each setting, we generate 50 independent datasets. For each successfully fitted dataset, we generate $B=100$ subject-level bootstrap samples and attempt to refit the model following the procedure described in Section~\ref{sec:bootstrap}.

\subsection{Fitting and numerical procedures}
\label{sec:simulation-fitting}
Except when the number of candidate classes was deliberately varied in Study 2, we fitted each simulated data set using the generating values of $K$ and $L$. The baseline grid consisted of five equally spaced intervals over $(0,5]$. The EM algorithm was run for at most 100 iterations, with relative observed-log-likelihood tolerance $10^{-4}$, as defined in~\eqref{eq:convergence}.

To reduce sensitivity to local maxima, three fitting attempts were made for each primary fit. The first uses the default initialization, while the other two use perturbed starting values based on the first fitted solution. We retained the converged fit with the highest observed-data log-likelihood and recorded failed attempts rather than terminating the simulation. Study 2 applied the same selection strategy separately to candidate $L=1$, $2$, and $3$ models. No oracle model using observed true class labels was included.

To account for label switching, we aligned the estimated latent class labels with the true class labels before evaluating class-specific parameter estimates and predictions. The alignment maximized the sum of fitted posterior probabilities assigned to the generating class labels. In Study 5, we first aligned the primary fit to the true labels, then aligned each bootstrap fit to that primary fit according to Section~\ref{sec:bootstrap}. This distinguished Monte Carlo class recovery from within-sample bootstrap label matching.

\subsection{Evaluation criteria}
\label{sec:simulation-criteria}
\paragraph{Parameter estimation.}
For parameter $\theta_j$ and simulation replicate $r$, let $\widehat\theta_{jr}$ denote the aligned estimate. If $\mathcal R_j$ is the set of replicates yielding a valid estimate and $R_j=|\mathcal R_j|$, we calculate
\begin{align}
\widehat{\operatorname{Bias}}_j
&=\frac{1}{R_j}\sum_{r\in\mathcal R_j}(\widehat\theta_{jr}-\theta_j),
&\widehat{\operatorname{MAE}}_j
&=\frac{1}{R_j}\sum_{r\in\mathcal R_j}|\widehat\theta_{jr}-\theta_j|,\notag\\
\widehat{\operatorname{RMSE}}_j
&=\left\{\frac{1}{R_j}\sum_{r\in\mathcal R_j}
(\widehat\theta_{jr}-\theta_j)^2\right\}^{1/2}.
\label{eq:simulation-error-metrics}
\end{align}
We also calculate the empirical standard deviation of the valid replicate estimates. The parameter groups comprise baseline levels, common class-specific intercept shifts, reference-class cause-specific slopes, class-specific slope modifications, and class-membership coefficients. The numbers of successful replicates are reported alongside the accuracy summaries to make the effect of fitting failures explicit.

\paragraph{Latent-class recovery.}
After class alignment, we measure the average posterior probability assigned to each subject's true class, maximum a posteriori (MAP) classification accuracy, mean posterior entropy, and bias in estimated class prevalence. Subject-level entropy is
\begin{equation}
\mathcal H_i=-\sum_{l=1}^L\widehat\xi_{il}\log\widehat\xi_{il},
\label{eq:class-entropy}
\end{equation}
with lower values indicating more concentrated posterior assignments. MAP accuracy is the proportion for which $\arg\max_l\widehat\xi_{il}=G_i$. The posterior-probability measure also reflects classification uncertainty, rather than only the most probable assignment.

\paragraph{Prediction accuracy.}
For the covariate profile $\mathbf z_0=\mathbf 0$ and $\mathbf x_0=\mathbf 0$, we evaluate predictions at $t\in\{\tau/4,\tau/2,3\tau/4,\tau\}$. We compare fitted and generating class-specific cause-specific hazards, class-specific CIFs, the class-probability-weighted hazard summary in~\eqref{eq:weighted-hazard}, and mixture CIFs in~\eqref{eq:mixture-predictions}. Prediction accuracy is summarized by MAE and RMSE across valid replicates. The weighted hazard is retained as a prespecified simulation target and is distinguished from the marginal hazard in~\eqref{eq:marginal-hazard}.

\paragraph{Class-count selection.}
For Study 2, the criteria are based on the observed-data log-likelihood $\widehat\ell$ of the retained fit for each candidate class count:
\begin{equation}
\mathrm{AIC}=-2\widehat\ell+2d,
\qquad \mathrm{BIC}=-2\widehat\ell+(\log n)d.
\label{eq:information-criteria}
\end{equation}
Here $d$ is the nominal parameter count in~\eqref{eq:parameter-count}. AIC and BIC performance is reported as the selection frequency for each candidate class count $L\in\{1,2,3\}$, with particular attention to the true value $L=2$.

\paragraph{Convergence and computational burden.}
Across all conditions, we record the proportion of attempted fits that converge, the number of EM iterations, the maximized observed-data log-likelihood, and the occurrence of fitting errors. Elapsed runtime, approximate CPU hours, and the numbers of primary and bootstrap fitting calls characterize computational burden. These summaries distinguish performance conditional on a successful fit from reliability across all attempted fits.

\paragraph{Bootstrap calibration.}
For each parameter and prespecified prediction in Study 5, the mean bootstrap standard error is compared with the empirical standard deviation of the corresponding estimates across independently generated data sets. Their ratio assesses standard-error calibration. We also report coverage and mean width of nominal $95\%$ bootstrap percentile intervals, together with the average number of successful bootstrap fits. Bootstrap failures are recorded separately and do not contribute to the percentile calculations.

\paragraph{Computational implementation.}
The simulations used multiple parallel workers for each study. In Studies 1--4, independent data sets were distributed across workers. The nominal numbers of primary fitting calls, counting three initializations per primary fit, were 18,000, 18,000, 6,900, and 5,400, respectively. Study 5 involved 100 primary data sets and up to 10,000 bootstrap refits. The reported worker-hours are elapsed time multiplied by the allocated number of workers and are not measurements of actual CPU utilization.

\subsection{Results}
\label{sec:simulation-results}
Across the five studies, 12,200 data sets were generated under 29 conditions. Parameter and prediction errors were evaluated using the successful fits with the generating number of classes, whereas class-count selection and convergence were assessed separately. The results reveal a distinction between numerical convergence, recovery of the underlying latent structure, and accuracy of population-level predictions. Detailed condition-specific results are provided in Supplementary Tables~\ref{tab:s-design}--\ref{tab:s-runtime}.

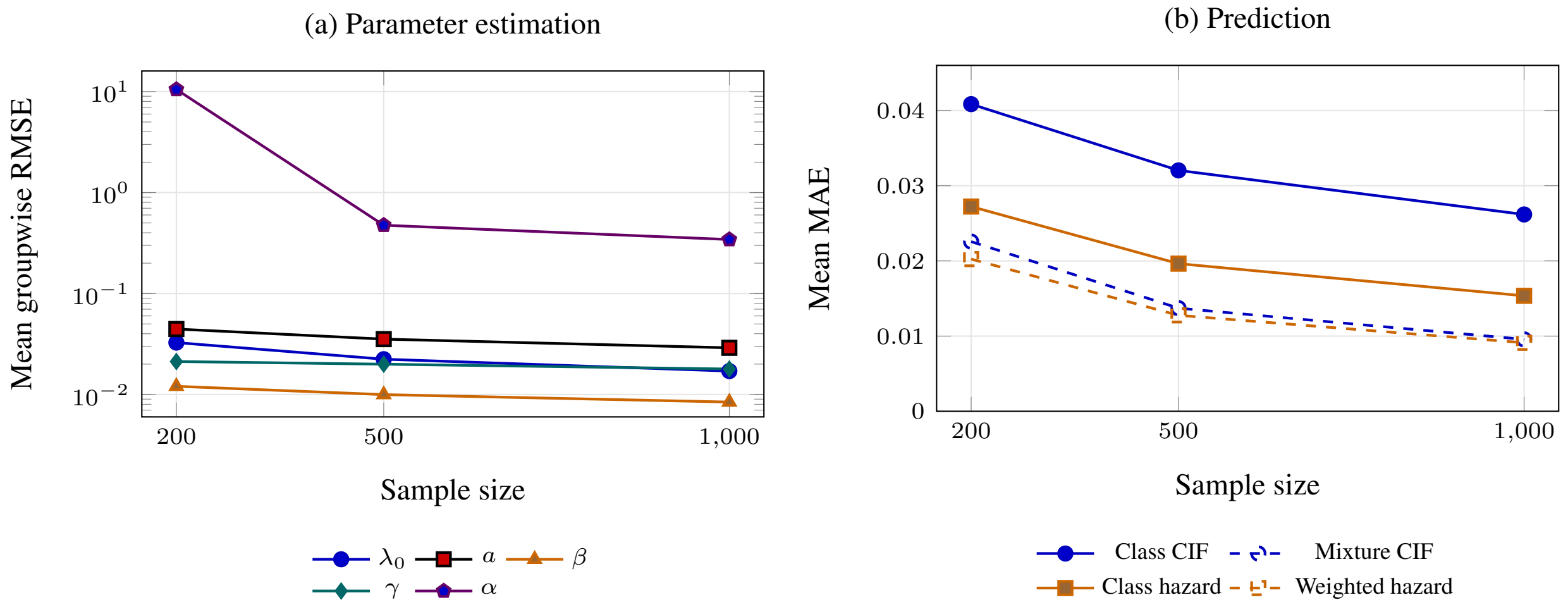
\begin{figure}[!t]
\centering
\begin{minipage}[t]{0.49\textwidth}
\centering
\begin{tikzpicture}
\begin{axis}[width=\linewidth,height=5.2cm,scale only axis=false,
    title={\small (a) Parameter estimation}, xlabel={Sample size},
    ylabel={Mean groupwise RMSE}, ymode=log, xtick={200,500,1000},
    xmin=150,xmax=1050, ymin=0.006,ymax=16,
    tick label style={font=\scriptsize},label style={font=\small},
    legend style={font=\scriptsize,draw=none,at={(0.5,-0.34)},anchor=north,legend columns=3},
    grid=major,grid style={gray!20}]
\addplot+[blue!75!black,mark=*,thick] coordinates {(200,0.03267647) (500,0.02237563) (1000,0.01706442)};
\addlegendentry{$\lambda_0$}
\addplot+[black,mark=square*,thick] coordinates {(200,0.04451216) (500,0.03535991) (1000,0.02901223)};
\addlegendentry{$a$}
\addplot+[orange!80!black,mark=triangle*,thick] coordinates {(200,0.01206089) (500,0.00997667) (1000,0.00841892)};
\addlegendentry{$\beta$}
\addplot+[teal!80!black,mark=diamond*,thick] coordinates {(200,0.02121416) (500,0.01996759) (1000,0.01788328)};
\addlegendentry{$\gamma$}
\addplot+[violet!80!black,mark=pentagon*,thick] coordinates {(200,10.50757851) (500,0.47510946) (1000,0.34281868)};
\addlegendentry{$\alpha$}
\end{axis}
\end{tikzpicture}
\end{minipage}\hfill
\begin{minipage}[t]{0.49\textwidth}
\centering
\begin{tikzpicture}
\begin{axis}[width=\linewidth,height=5.2cm,scale only axis=false,
    title={\small (b) Prediction}, xlabel={Sample size}, ylabel={Mean MAE},
    xtick={200,500,1000}, xmin=150,xmax=1050,ymin=0,ymax=0.046,
    ytick={0,0.01,0.02,0.03,0.04},scaled y ticks=false,
    y tick label style={/pgf/number format/fixed,/pgf/number format/precision=2},
    tick label style={font=\scriptsize},label style={font=\small},
    legend style={font=\scriptsize,draw=none,at={(0.5,-0.34)},anchor=north,legend columns=2},
    grid=major,grid style={gray!20}]
\addplot+[blue!75!black,mark=*,thick] coordinates {(200,0.04085272) (500,0.03203880) (1000,0.02617551)};
\addlegendentry{Class CIF}
\addplot+[blue!75!black,dashed,mark=o,thick] coordinates {(200,0.02256696) (500,0.01371513) (1000,0.00956196)};
\addlegendentry{Mixture CIF}
\addplot+[orange!80!black,mark=square*,thick] coordinates {(200,0.02723000) (500,0.01963671) (1000,0.01535829)};
\addlegendentry{Class hazard}
\addplot+[orange!80!black,dashed,mark=square,thick] coordinates {(200,0.02024491) (500,0.01276230) (1000,0.00911362)};
\addlegendentry{Weighted hazard}
\end{axis}
\end{tikzpicture}
\end{minipage}
\caption{Estimation and prediction accuracy in Study 1. Panel (a) displays the mean of the condition-specific groupwise RMSEs on a logarithmic vertical scale. Panel (b) displays the MAE averaged over the relevant prediction targets (causes, classes where applicable, and evaluation times) and simulation conditions at each sample size. Both panels average over the two censoring levels and two separation levels. Weighted hazard denotes the class-probability-weighted hazard summary in~\eqref{eq:weighted-hazard}. All summaries are conditional on successful primary fits.}
\label{fig:sim-accuracy}
\end{figure}

\paragraph{Estimation and prediction accuracy (Study 1).}
Increasing the sample size improved estimation across all five parameter groups. Figure~\ref{fig:sim-accuracy} summarizes the changes in RMSE and prediction MAE. The most pronounced improvement was observed for the class-membership coefficients $\boldsymbol\alpha$. Their groupwise RMSE ranged from 5.68 to 13.97 at $n=200$, decreased to 0.41--0.60 at $n=500$, and further decreased to 0.33--0.36 at $n=1000$. At $n=200$, the corresponding MAEs ranged from 1.34 to 2.58, substantially below the RMSEs, indicating that particularly large errors contributed to the poor small-sample performance. Baseline and reference-class slope estimates were more stable on their respective scales. The RMSE of the baseline levels decreased from 0.030--0.038 at $n=200$ to 0.014--0.020 at $n=1000$, while that of $\boldsymbol\beta_{k1}$ decreased from 0.011--0.013 to 0.008--0.009. The reductions were less pronounced for the class-specific slope modifications $\boldsymbol\gamma_{kl}$. These comparisons concern absolute errors on different parameter scales and do not imply equivalent relative accuracy across groups. Increasing random censoring generally increased errors in the baseline levels and predictions, although the pattern was not uniform for every parameter group (Supplementary Table~\ref{tab:s-param}).

Prediction at the reference covariate profile improved with sample size under every combination of censoring and separation. Averaging the target-specific MAEs over causes, evaluation times, and the four conditions at each sample size, the mixture CIF error decreased from 0.0226 at $n=200$ to 0.0096 at $n=1000$. The corresponding class-specific CIF error decreased from 0.0409 to 0.0262. Errors in the probability-weighted hazard summary also remained below those of the class-specific hazards in every condition when averaged over the corresponding targets. Stronger hazard separation generally improved class-specific CIF estimation at the larger sample sizes, but it did not consistently improve every hazard or mixture prediction target. Thus, averaging over the latent classes yielded more accurate predictions than estimating the individual class-specific functions under the conditions examined.

Despite these improvements, MAP classification accuracy remained between 54.4\% and 58.0\% across the 12 conditions. The stronger separation setting yielded greater MAP accuracy than the corresponding weak separation setting at each sample size and censoring level, but increasing $n$ did not produce a comparable improvement in individual class recovery. The convergence rate was 98.2--99.6\% at $n=200$ and 100\% at both larger sample sizes. Mean iteration counts decreased from 12.6--15.8 at $n=200$ to 6.9--8.1 at $n=1000$. The high convergence rates therefore did not, by themselves, imply precise estimation of the class-membership model or reliable classification.

\paragraph{Class recovery and class-count selection (Study 2).}
Stronger membership signal improved classification under both class-balance settings (Table~\ref{tab:sim-selection}). MAP accuracy increased from 53.4\% to 59.8\% in the balanced setting and from 57.8\% to 61.9\% in the imbalanced setting. Nevertheless, the mean posterior probabilities assigned to the true class remained low, ranging from 0.462 to 0.578 across the class-specific summaries. The apparently higher MAP accuracy under imbalance should be interpreted in light of the 70\% target prevalence of the majority class. A rule assigning all subjects to that class would attain approximately 70\% accuracy at the target prevalence, although it would provide no meaningful recovery of the minority class. Under imbalance, the fitted minority-class prevalence was overestimated by 14.7--15.9 percentage points on average, compared with absolute biases of 1.6--2.7 percentage points in the balanced setting.

Neither information criterion reliably identified the generating class count. AIC selected two classes in only 0.2--2.4\% of replications and selected one class in 97.2--99.8\%. BIC selected one class in every replication. This occurred despite convergence rates of at least 99.4\% for the candidate fits. The modest likelihood gains from adding latent classes were generally insufficient to offset the corresponding complexity penalties. Under the separation, event incidence, censoring, and sample size examined here, the observed data thus provided limited evidence for the additional latent structure. These results suggest that a numerically successful fit with a prespecified class count should not be interpreted as evidence that the class count is recoverable. The theoretical results in Section~\ref{sec:theory} concern fixed class counts and do not establish consistency of the selection criteria.

\begin{table}[!htbp]
\centering
\caption{Class recovery and selection of the generating two-class model in Study 2. Posterior probabilities are averages within the respective true classes. MAP accuracy and selection frequencies are percentages. AIC and BIC selection frequencies use 500 data sets per condition, while the recovery measures use successful two-class fits.}
\label{tab:sim-selection}
\small
\setlength{\tabcolsep}{4pt}
\begin{tabular}{@{}llrrrrrr@{}}
\toprule
& & & \multicolumn{2}{c}{Posterior probability} & & \multicolumn{2}{c}{Select $L=2$ (\%)} \\
\cmidrule(lr){4-5}\cmidrule(l){7-8}
Balance & Signal & Valid & Class 1 & Class 2 & MAP (\%) & AIC & BIC \\
\midrule
Balanced & Weak & 499 & 0.531 & 0.500 & 53.4 & 0.2 & 0.0 \\
Balanced & Strong & 500 & 0.578 & 0.523 & 59.8 & 2.4 & 0.0 \\
Imbalanced & Weak & 500 & 0.560 & 0.462 & 57.8 & 1.2 & 0.0 \\
Imbalanced & Strong & 499 & 0.567 & 0.523 & 61.9 & 1.0 & 0.0 \\
\bottomrule
\end{tabular}
\end{table}

\paragraph{Baseline-hazard structure and misspecification (Study 3).}
The estimation procedure was numerically stable across the five baseline shapes, with convergence rates of 99.8--100\%. The groupwise baseline RMSE ranged from 0.0184 to 0.0224 across the four correctly specified piecewise-constant conditions and was 0.0189 for the smooth-baseline condition, where baseline levels were compared with the generating hazard averaged over each fitted interval. The class-membership coefficient RMSE ranged from 0.405 to 0.434 across all five conditions. Relative to the increasing baseline, the smooth-baseline condition yielded similar mean absolute errors for the class-specific CIFs (0.0258 versus 0.0253) and class-specific hazards (0.0162 versus 0.0159). Its mixture CIF MAE was 0.0115, compared with 0.0123--0.0133 across the correctly specified conditions. The corresponding MAP accuracies were between 55.8\% and 56.4\% across all five conditions. The five-interval approximation therefore did not produce a discernible deterioration in the reported prediction errors for the particular smooth baseline considered. The comparison is specific to the generating shapes and fitted grid. The misspecified setting lies outside the correctly specified fixed-grid model of Section~\ref{sec:theory}, and these results do not establish robustness to arbitrary baseline misspecification.

\paragraph{Model complexity (Study 4).}
Increasing the number of causes or classes and the number of covariates had comparatively little effect on numerical convergence, which remained between 99.0\% and 100\%. The most demanding setting, with $K=2$, $L=3$, and moderate covariate dimensions, required an average of 23.8 iterations and attained 99.0\% convergence, compared with 9.4 iterations and 100\% convergence in the low-dimensional two-cause, two-class setting. The class-membership coefficient RMSE increased with covariate dimension within each of the three cause--class combinations, reaching 1.329 in the moderate-dimensional three-class setting. For the three-class settings, MAP accuracy was 41.5--43.0\%, compared with 54.7--56.4\% for two classes. Because the classification tasks and generating class proportions differ, these raw accuracies should not be interpreted as a direct comparison of classification difficulty on a common scale. In the three-class settings, the prevalence of class 1 was underestimated by 7.2--7.7 percentage points, while that of class 3 was overestimated by 6.3--6.5 percentage points. Nonetheless, mean mixture CIF MAEs remained between 0.0107 and 0.0140 across all six settings. Thus, increasing model complexity affected the recovery of latent structure more clearly than it affected population-level CIF prediction in these experiments (Supplementary Tables~\ref{tab:s-param}--\ref{tab:s-pred}).

\paragraph{Bootstrap uncertainty quantification (Study 5).}
The bootstrap study revealed limitations that were not apparent from the primary-fit convergence rates. Of the 50 generated data sets in each condition, all 50 regular data sets and 49 small-sample, weak-separation data sets yielded successful primary fits. However, bootstrap summaries were available for only 44 and 19 data sets, respectively. Among these data sets, the average numbers of successful bootstrap refits out of 100 were 75.4 and 26.2, respectively (Table~\ref{tab:sim-bootstrap}). Accordingly, the interval calibration results are conditional on the availability of bootstrap summaries and do not describe the performance of the procedure across all attempted data sets.

In the regular condition, mean empirical coverage of nominal 95\% percentile intervals was 83.8\% for parameters and 83.2\% for predictions. The corresponding mean ratios of bootstrap standard error to empirical standard deviation were 0.888 and 0.772. In the small-sample condition, mean coverage was 83.3\% for parameters and 87.1\% for predictions. Although the mean standard-error ratio for predictions was close to one (0.970), the mean parameter ratio was 2.046. This latter value was driven by the class-membership coefficients, whose ratios ranged from 5.91 to 12.88 and whose mean interval widths ranged from 53.59 to 89.40 on the logit-coefficient scale. The median parameter ratio in this setting was only 0.903, illustrating the heterogeneity in calibration across parameters. The higher average prediction coverage in the small-sample condition should not be interpreted as improved bootstrap performance, given the substantially lower number of contributing data sets and successful refits. Overall, the bootstrap intervals exhibited undercoverage on average in both conditions, and the available results do not establish reliable nominal-level inference, particularly when class separation is weak and censoring is substantial. Target-specific results are reported in Supplementary Table~\ref{tab:s-bootstrap}.

\begin{table}[!htbp]
\centering
\caption{Bootstrap calibration in Study 5. Coverage and standard-error (SE) ratios are unweighted averages across the 22 scalar parameter targets or 48 prediction targets within each condition. Available data sets are those contributing bootstrap summaries out of 50 attempted data sets. Successful refits are averaged over those data sets, out of 100 requested bootstrap samples. Coverage is expressed as a percentage.}
\label{tab:sim-bootstrap}
\small
\setlength{\tabcolsep}{4pt}
\begin{tabular}{@{}llrrrrr@{}}
\toprule
Condition & Target & Available & Mean refits & Coverage & Mean SE & Median SE \\
& type & data sets & & (\%) & ratio & ratio \\
\midrule
Regular & Parameter & 44 & 75.4 & 83.8 & 0.888 & 0.682 \\
Regular & Prediction & 44 & 75.4 & 83.2 & 0.772 & 0.741 \\
Small, weak & Parameter & 19 & 26.2 & 83.3 & 2.046 & 0.903 \\
Small, weak & Prediction & 19 & 26.2 & 87.1 & 0.970 & 0.907 \\
\bottomrule
\end{tabular}
\end{table}

\paragraph{Computational burden and overall findings.}
The recorded elapsed times were 85.9, 89.6, 25.0, 77.7, and 32.9 hours for Studies 1--5, respectively, with 39 allocated workers in each study (Supplementary Table~\ref{tab:s-runtime}). These times reflect different numbers of simulated data sets, model fits, bootstrap refits, and parallel execution strategies and should not be interpreted as controlled comparisons of computational efficiency. Taken together, the studies show that population-level risk summaries were estimated more accurately than class-specific functions under the investigated settings. Estimating latent-class effects, recovering the number and membership of classes, and obtaining calibrated bootstrap intervals were considerably more challenging. These patterns do not contradict the identifiability and large-sample results in Section~\ref{sec:theory}. Population-level identifiability does not imply accurate individual class allocation, and positive definite information at a fixed parameter vector does not preclude poor conditioning under weak separation. Numerical convergence alone cannot establish accurate estimation or reliable inference.

%%%
\section{Application to melanoma data}
\label{sec:melanoma}

\subsection{Data and model specification}
\label{sec:melanoma-data}
We illustrate the proposed LC--AH model using the melanoma data described by \cite{cirenajwis_et_al_2015}. The original study included gene-expression profiles from 214 cutaneous melanoma tumor samples, together with survival information and clinical and demographic characteristics. The present analysis focuses on the clinical and demographic predictors and includes 176 patients. Death attributable to melanoma was defined as the event of primary interest ($k=1$), and death from other causes was treated as a competing event ($k=2$). Of the 176 patients, 92 (52.3\%) died from melanoma, 24 (13.6\%) died from other causes, and 60 (34.1\%) were right-censored. The mean age was 62.1 years, and 59.1\% of the patients were male. Regional-stage tumors accounted for 68.2\% of the cohort, and lymph-node tissue was the most common tissue category (67.6\%).

We included age and gender in the multinomial logistic model for latent-class membership, and age, tumor stage, and tissue type in the cause-specific additive hazards model. Female gender served as the reference category in the membership model, while general stage and cutaneous tissue served as the reference categories for the respective categorical predictors in the hazards model. Thus, the membership model contained $q=2$ covariates in addition to the intercept, and the hazards model contained $p_z=9$ covariates. Gene-expression measurements were not included in either component of the fitted model. We fitted models with $L=2,3,4,$ and $5$ latent classes using the EM procedure described earlier. The reported parameter counts correspond to five piecewise-constant baseline intervals per cause under the proposed model parameterization.

\subsection{Selection of the number of latent classes}
\label{sec:melanoma-selection}
Following the criteria considered by \citet{fei_et_al_2024}, we assessed the candidate models using AIC, BIC, the standardized entropy index, and ICL-BIC. In addition to the likelihood-based criteria defined in the simulation study, we considered the posterior classification entropy
\begin{equation}
H_L=-\sum_{i=1}^{n}\sum_{l=1}^{L}
\widehat\xi_{il}\log\widehat\xi_{il},
\qquad
E_L=1-\frac{H_L}{n\log L},
\label{eq:melanoma-entropy}
\end{equation}
where $n=176$ and $\widehat\xi_{il}$ denotes the fitted posterior probability of membership in class $l$. Higher values of $E_L$ indicate more concentrated posterior class-membership probabilities. The entropy-adjusted criterion is defined as
\begin{equation}
\mathrm{ICL\text{-}BIC}=\mathrm{BIC}+2H_L.
\label{eq:melanoma-icl}
\end{equation}
This criterion favors models that achieve a satisfactory likelihood while limiting both model complexity and uncertainty in class allocation.

\begin{table}[!htbp]
\centering
\caption{Comparison of candidate LC--AH models for the melanoma data ($n=176$). The number of fitted parameters is denoted by $d$. Smaller AIC, BIC, and ICL-BIC values and larger entropy indices ($E_L$) are preferred. Boldface identifies the preferred value for each criterion.}
\label{tab:melanoma-model-selection}
\small
\setlength{\tabcolsep}{4pt}
\begin{tabular}{@{}rrrrrrr@{}}
\toprule
$L$ & $d$ & Log-likelihood & AIC & BIC & $E_L$ & ICL-BIC \\
\midrule
2 & 50  & $-286.294$ & \textbf{672.59} & \textbf{831.11} & 0.1954 & \textbf{1027.43} \\
3 & 72  & $-281.441$ & 706.88 & 935.16 & 0.2490 & 1225.57 \\
4 & 94  & $-280.540$ & 749.08 & 1047.10 & \textbf{0.4594} & 1310.92 \\
5 & 116 & $-280.392$ & 792.78 & 1160.56 & 0.4374 & 1479.31 \\
\bottomrule
\end{tabular}
\end{table}

Table~\ref{tab:melanoma-model-selection} shows that the observed-data log-likelihood improves as the number of classes increases, but the improvement is modest relative to the increase in model complexity. The EM log-likelihood trajectories increased monotonically for the four fitted models, with more gradual improvements in the larger models. Increasing $L$ from two to five adds 66 parameters and improves the log-likelihood by only 5.90. Consequently, AIC, BIC, and ICL-BIC all favor the two-class model. Although the four-class model attains the highest standardized entropy index, its improvement in posterior class separation does not compensate for the additional complexity under the other criteria. We therefore retained the two-class model for substantive interpretation. This selection is relative to the candidate models with at least two classes and does not establish that a two-class model is preferable to a one-class additive hazards model.

The standardized entropy index of 0.1954 for the retained model also indicates considerable uncertainty in individual class allocation. Thus, although the two-class solution is the most parsimonious of the candidate latent-class models according to the penalized criteria, the estimated classes should be interpreted as probabilistic representations of risk heterogeneity rather than as sharply separated patient subgroups.

\subsection{Estimated class-specific associations}
\label{sec:melanoma-associations}
For the retained two-class model, the fitted class-membership coefficient vector for Class~2, relative to Class~1, is
\[
\widehat{\boldsymbol\alpha}_2
=(0.9644,-0.1508,-1.5492)^\top,
\]
where the elements correspond to the intercept, age, and the indicator for male gender, respectively. Holding age fixed, the estimated odds of membership in Class~2 rather than Class~1 are approximately $\exp(-1.5492)=0.212$ times as large for males as for females. The age coefficient is also negative, indicating lower estimated odds of Class~2 membership with increasing age on the scale used in the membership model. These associations concern the fitted probabilities of membership in the latent classes and should be distinguished from direct covariate effects on the event-specific hazards.

For Class~2, the estimated common additive hazard shift is $\widehat a_2=0.0175$. At the zero event-covariate profile, the fitted hazard in Class~2 therefore exceeds that in Class~1 by 0.0175 for each cause. At other covariate profiles, the class-specific slope modifications also contribute to the hazard difference. In particular, for cause $k$, the estimated contrast between the two class-specific hazards is $\widehat a_2+\widehat{\boldsymbol\gamma}_{k2}^{\top}\mathbf z$. The positive common shift does not, by itself, imply a uniformly higher hazard or cumulative incidence in Class~2 for all covariate profiles.

\begin{table}[!htbp]
\centering
\caption{Estimated covariate effects in the selected two-class additive hazards model. Class~1 effects are the fitted reference-class coefficients $\widehat{\boldsymbol\beta}_{k1}$, while Class~2 effects are the sums $\widehat{\boldsymbol\beta}_{k1}+\widehat{\boldsymbol\gamma}_{k2}$, computed from the reported estimates. Coefficients represent additive differences in cause-specific hazards on the modeled covariate and follow-up scales.}
\label{tab:melanoma-class-effects}
\small
\setlength{\tabcolsep}{6pt}
\begin{tabular}{@{}lrrrr@{}}
\toprule
 & \multicolumn{2}{c}{Melanoma death} & \multicolumn{2}{c}{Other-cause death} \\
\cmidrule(lr){2-3}\cmidrule(l){4-5}
Covariate & Class 1 & Class 2 & Class 1 & Class 2 \\
\midrule
Age                    &  0.0440 &  0.0106 &  0.0272 &  0.0000 \\
\addlinespace
\multicolumn{5}{@{}l}{\textit{Tumor stage (reference: general)}} \\
\quad In-transit       & -0.2825 & -0.2815 &  0.1043 &  0.0046 \\
\quad Local            & -0.6152 & -0.5249 &  0.0912 &  0.0579 \\
\quad Primary          & -0.7043 & -0.7005 &  0.2371 &  0.0574 \\
\quad Regional         & -0.4276 & -0.4373 &  0.1045 &  0.0395 \\
\addlinespace
\multicolumn{5}{@{}l}{\textit{Tissue type (reference: cutaneous)}} \\
\quad Lymph node       & -0.0385 & -0.2189 &  0.0383 &  0.0179 \\
\quad Other            &  0.5112 &  0.4349 & -0.0157 & -0.0397 \\
\quad Subcutaneous     &  0.0620 & -0.0783 &  0.1088 &  0.0573 \\
\quad Visceral         &  0.8447 &  0.5452 &  0.0687 &  0.0216 \\
\bottomrule
\end{tabular}
\end{table}

Table~\ref{tab:melanoma-class-effects} presents the covariate-specific hazard coefficients for the two classes. For melanoma death, all four tumor-stage contrasts are negative in both classes relative to general stage, whereas the corresponding contrasts for death from other causes are positive. The magnitude of several estimated effects differs between classes. For example, the visceral-tissue contrast for melanoma death is 0.8447 in Class~1 and 0.5452 in Class~2, while the lymph-node contrast is $-0.0385$ and $-0.2189$, respectively. The subcutaneous-tissue contrast for melanoma death also differs in direction between the two classes. For death from other causes, the primary-stage contrast decreases from 0.2371 in Class~1 to 0.0574 in Class~2. These estimates illustrate how the proposed model permits the association of a clinical characteristic with the hazard of a particular event to depend on latent-class membership. As confidence intervals are not available for the reported coefficients, the differences in Table~\ref{tab:melanoma-class-effects} should be interpreted descriptively rather than as evidence of statistically significant differences in covariate effects across classes.

\subsection{Class-specific cumulative incidence}
\label{sec:melanoma-cif}
\begin{figure}
\centering
\includegraphics[width=\linewidth]{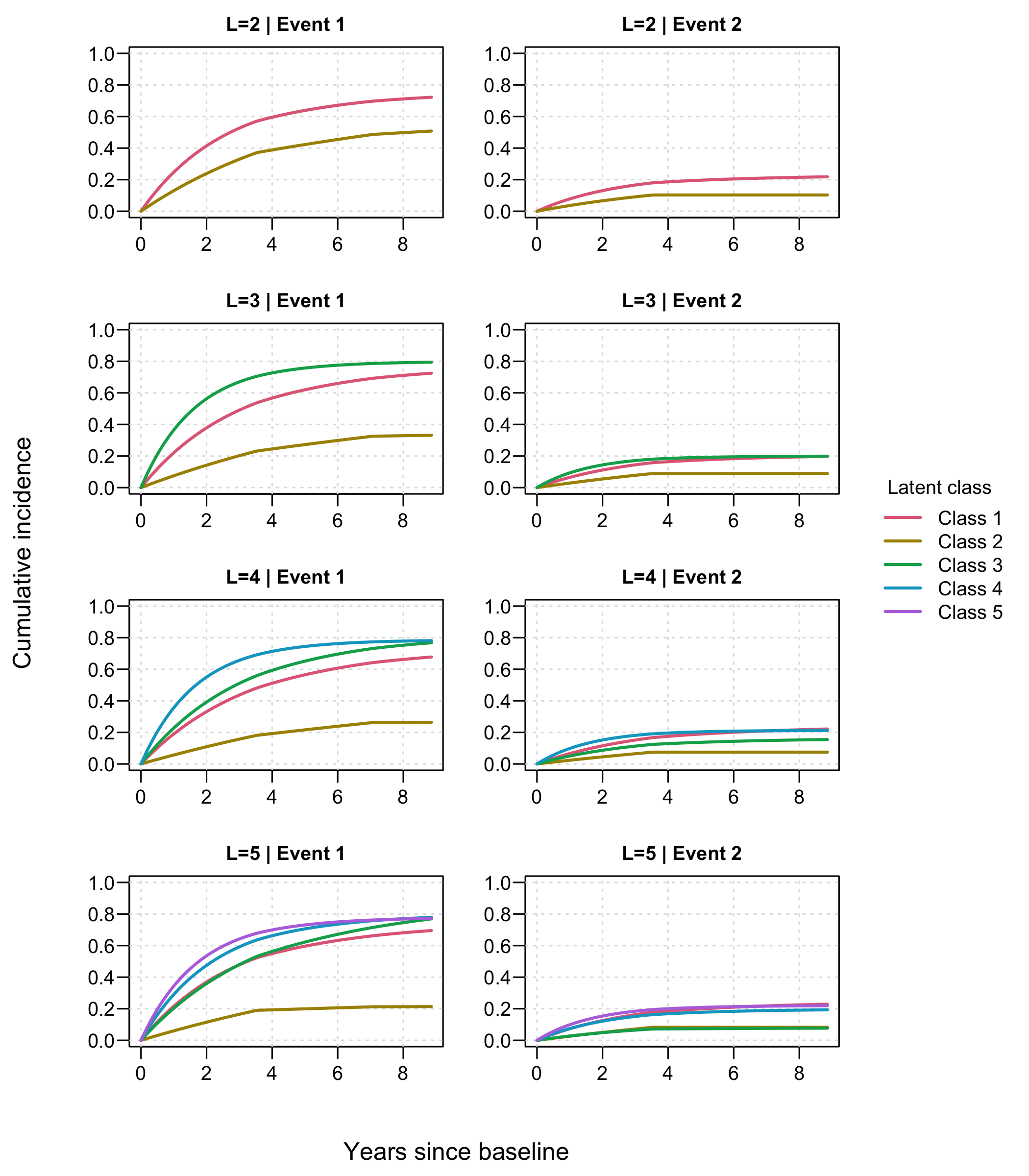}
\caption{Fitted class-specific cumulative incidence functions for melanoma death and death from other causes under LC--AH models with two to five latent classes. Class labels are specific to each fitted model and are not intended to identify corresponding subgroups across panels.}
\label{fig:melanoma-cif}
\end{figure}

Figure~\ref{fig:melanoma-cif} presents the fitted class-specific cumulative incidence functions (CIFs) for the candidate models. In the two-class model, the fitted curves exhibit distinct trajectories for both causes, with more pronounced separation for melanoma death. In the three-class model, Classes~1 and~3 have nearly overlapping CIFs for death from other causes. Similar overlap is observed among some classes in the four- and five-class models, indicating that additional classes do not consistently provide distinct fitted cumulative-incidence trajectories. These patterns complement the likelihood-based preference for the two-class solution, although separation of the fitted curves alone does not establish accurate subject-level classification.

Overall, the melanoma analysis illustrates the ability of the LC--AH model to represent heterogeneity in competing event processes through covariate-dependent class probabilities, additive hazard shifts, and class-specific regression effects. The results also reflect the distinction between obtaining distinct fitted risk functions and reliably recovering individual latent-class membership. Neither the fitted curves nor the entropy index establish that the sufficient population-level identifiability and regularity conditions in Section~\ref{sec:theory} hold for this cohort. In this relatively small cohort, particularly given the limited number of deaths from other causes, the low entropy index and lack of uncertainty estimates warrant caution in assigning clinical or biological meaning to the fitted classes. Further analyses with a one-class comparator, assessment of uncertainty, and independent validation would be needed to establish the incremental value and reproducibility of the latent-class representation.

\section{Conclusion}
\label{sec:conclusion}
We have developed the LC--AH model for competing-risks data that represents unobserved population heterogeneity through covariate-dependent class probabilities, a common additive class shift across causes, and class- and cause-specific covariate effects. The proposed parameterization provides a direct interpretation of differences in instantaneous event rates while retaining a common temporal baseline structure across classes for each cause. The EM estimation procedure profiles out the baseline levels, reducing the remaining optimization to the membership and event-process components. Under sufficient conditions, we establish identifiability up to label permutation, strong consistency, and asymptotic normality of global likelihood maximizers, including positive definiteness of the Fisher information for fixed class counts and baseline grids. The framework also yields covariate-specific risk predictions that integrate over uncertainty in latent-class membership.

The simulation results highlight a distinction between numerical convergence, accurate recovery of latent classes, and estimation of the observable event distribution. Estimation generally improved with sample size, and mixture CIFs were estimated more accurately than their class-specific counterparts at the reference covariate profile. In the settings examined, the mixture predictions were also comparatively stable under changes in baseline-hazard shape and model complexity. However, even when the generating number of classes was specified, class-membership estimation and individual class recovery remained challenging. In the class-count selection study, AIC rarely selected the generating two-class model and BIC invariably selected a one-class model, despite generally successful numerical optimization of the candidate models. The bootstrap analysis further revealed undercoverage of nominal percentile confidence intervals and substantial losses of successful refits under the less favorable setting. These findings suggest that estimation of population-level risk functions may be less sensitive to limited information about latent structure than estimation and inference for the underlying class-specific parameters. They also emphasize the importance of assessing classification uncertainty and bootstrap reliability in addition to convergence.

The melanoma analysis illustrates how the proposed model can provide a description of heterogeneity in the associations of demographic and clinical characteristics with melanoma death and death from other causes. Among models with two to five classes, the penalized likelihood criteria favored the two-class specification, and the fitted coefficients and CIFs illustrated differences in associations and risk profiles across the two classes. Nevertheless, the substantial posterior uncertainty in class allocation, the relatively small cohort, and the absence of interval estimates warrant a descriptive interpretation of the fitted risk profiles rather than their identification as distinct biological subtypes. A comparison with a one-class model and validation in independent data are needed to establish the incremental predictive and substantive value of introducing latent classes.

Several extensions merit investigation. First, weaker identifiability conditions and theoretical analysis under diminishing class separation would extend the fixed-configuration results established here. Regularization of membership coefficients and class-specific slope modifications, together with alternative criteria for selecting the number of classes, may be useful when class separation is limited or the number of events per cause is small. Second, adaptive or penalized baseline estimation and its theoretical properties under data-dependent grids merit investigation. Constraints that ensure nonnegative hazards over the intended prediction domain, rather than only over observed exposure intervals, would further extend the applicability of the model. More flexible temporal patterns of class-specific effects could also be considered when supported by the available data. Third, inference that accounts for uncertainty in class-count selection and baseline specification, along with more stable uncertainty quantification under weak class separation, remains an important methodological objective. Ultimately, the proposed framework offers a way to investigate heterogeneity on the additive hazard scale without requiring deterministic subgroup assignment. Its practical value depends on distinguishing reliable risk prediction from the more demanding task of identifying and interpreting the latent structure itself.

\appendix
\section{Proofs of the theoretical results}
\label{app:theory}

We use the following elementary fact in the proofs of identifiability and positive definiteness of the Fisher information. For pairwise distinct real numbers $b_1,\ldots,b_M$, the functions $e^{-b_jt}$ and $te^{-b_jt}$ are linearly independent on any open interval. Indeed, if $\sum_j(c_j+d_jt)e^{-b_jt}=0$ on such an interval, analyticity extends the identity to all real $t$. Dividing by the exponential corresponding to the smallest $b_j$ and letting $t\to\infty$ shows that its affine coefficient must vanish identically. The argument is repeated for the remaining rates. In particular, the exponentials alone are linearly independent.

\subsection{Proof of Theorem~\ref{thm:identifiability}}
\label{app:identifiability}

\begin{proof}
Consider two admissible parameter vectors inducing the same observed-data distribution, with the second denoted by a superscript $*$.

\emph{Recovery of the event distribution.}
Let $g_k(t\mid\mathbf x,\mathbf z)$ and $f_k(t\mid\mathbf x,\mathbf z)$ denote the conditional subdensities of an observed cause-$k$ event and of an underlying cause-$k$ event, respectively, and let $R(t\mid\mathbf x,\mathbf z)=\Pr(\widetilde T\ge t\mid\mathbf x,\mathbf z)$. By (A1), the censoring survival factor cancels from the ratio
\[
\frac{g_k(t\mid\mathbf x,\mathbf z)}{R(t\mid\mathbf x,\mathbf z)}
=\frac{f_k(t\mid\mathbf x,\mathbf z)}{S^{\mathrm{mix}}(t\mid\mathbf x,\mathbf z)}
=\lambda_k^{\mathrm{marg}}(t\mid\mathbf x,\mathbf z).
\]
The denominator is positive because the censoring survival probabilities and event survival probabilities are positive on the finite horizon. The marginal hazards determine $S^{\mathrm{mix}}=\exp\{-\int_0^t\sum_k\lambda_k^{\mathrm{marg}}(u)\,du\}$ and $f_k=S^{\mathrm{mix}}\lambda_k^{\mathrm{marg}}$, where covariate arguments are suppressed. Equality of the observed laws thus gives equality of these functions for almost every covariate profile and time, extending to each interval interior by continuity in time.

\emph{Recovery and alignment of the first-interval rates.}
For $0<t<t_1$,
\begin{align}
S^{\mathrm{mix}}(t\mid\mathbf x,\mathbf z)
&=\sum_{l=1}^L\pi_l(\mathbf x)e^{-t\rho_{l1}(\mathbf z)},
\label{eq:ident-survival-expansion}\\
f_k(t\mid\mathbf x,\mathbf z)
&=\sum_{l=1}^L\pi_l(\mathbf x)\lambda_{kl,1}(\mathbf z)
e^{-t\rho_{l1}(\mathbf z)}.
\label{eq:ident-density-expansion}
\end{align}
Exponential independence and positivity of the weights imply that the first-interval survival function identifies the unordered rates and corresponding weights at almost every profile with $\mathbf z\in\mathcal D$. Since there are exactly $L$ distinct rates there, any competing representation with $L$ positive weights must also have $L$ distinct rates. In particular,
\begin{equation}
\{\rho_{l1}(\mathbf z):1\le l\le L\}
=\{\rho^*_{l1}(\mathbf z):1\le l\le L\}.
\label{eq:ident-unordered-rates}
\end{equation}
This equality extends to every $\mathbf z\in\mathcal Z\cap\mathcal D$: $\mathcal D$ is open, the ordered rates are continuous, and the equality holds almost surely under the distribution of $\mathbf Z$ on $\mathcal D$.

Under (A3)(i), the pairwise coincidence sets in (A2) are empty or proper affine hyperplanes. Hence $\mathcal Z\cap\mathcal D$ contains an open ball. The ordering of each representation's rates is constant on this ball. Equation~\eqref{eq:ident-unordered-rates} therefore matches the rates by a common permutation on the ball, and the matched affine functions must coincide everywhere.

Under (A3)(ii), for each $j$, consider
\[
P_j(w,u)=\prod_{l=1}^L\{w-\rho_{l1}(\mathbf z^{(j)}+u\mathbf v)\}.
\]
For each fixed $w$, this polynomial and its starred counterpart have degree at most $L$ in $u$. By~\eqref{eq:ident-unordered-rates}, they agree at $L+1$ distinct values of $u$ and hence identically. Substituting any unstarred affine rate for $w$ in the starred product shows that one factor vanishes identically in $u$, establishing a matching along the line. The distinct directional slopes determine the same matching on every line, since these slopes do not depend on $j$. Equality at the $p_z+1$ affinely independent profiles then identifies the matched affine functions. Thus, under either condition, a common permutation $\sigma$ satisfies
\begin{equation}
\rho^*_{\sigma(l),1}(\mathbf z)=\rho_{l1}(\mathbf z)
\quad\text{for all }\mathbf z\in\mathbb R^{p_z},\quad l=1,\ldots,L.
\label{eq:ident-aligned-first}
\end{equation}

\emph{Recovery of membership and first-interval parameters.}
With the rates aligned, exponential independence in~\eqref{eq:ident-survival-expansion} and~\eqref{eq:ident-density-expansion} gives
\[
\pi^*_{\sigma(l)}(\mathbf x)=\pi_l(\mathbf x),
\qquad
\pi^*_{\sigma(l)}(\mathbf x)\lambda^*_{k,\sigma(l),1}(\mathbf z)
=\pi_l(\mathbf x)\lambda_{kl,1}(\mathbf z)
\]
almost surely on $\{\mathbf Z\in\mathcal D\}$. Dividing by the positive weights and extending by continuity in $\mathbf z$ identifies the matched first-interval cause-specific hazards on $\mathcal Z\cap\mathcal D$. By (A3), this set contains $p_z+1$ affinely independent points, which identify all their affine intercepts and slopes.

A relabeling with new class $l$ corresponding to old class $s(l)$ is implemented by
\begin{align*}
a_l'&=a_{s(l)}-a_{s(1)},&
h_{0k,r}'&=h_{0k,r}+a_{s(1)},\\
\boldsymbol\beta_{k1}'&=\boldsymbol\beta_{k1}+\boldsymbol\gamma_{k,s(1)},&
\boldsymbol\gamma_{kl}'&=\boldsymbol\gamma_{k,s(l)}-\boldsymbol\gamma_{k,s(1)},\\
\boldsymbol\alpha_l'&=\boldsymbol\alpha_{s(l)}-\boldsymbol\alpha_{s(1)}.
\end{align*}
This invertible transformation preserves the reference constraints and permutes the hazard functions and membership probabilities together. Applying it to the second model using $s=\sigma$ aligns the labels and reference class. Under the reference-class constraints, the intercept and slope of $\lambda_{k1,1}$ identify $h_{0k,1}$ and $\boldsymbol\beta_{k1}$, and the contrasts with $\lambda_{kl,1}$ identify $a_l$ and $\boldsymbol\gamma_{kl}$. Furthermore,
\[
\log\{\pi_l(\mathbf X)/\pi_1(\mathbf X)\}
=\boldsymbol\alpha_l^\top\widetilde{\mathbf X},
\qquad l>1.
\]
Equality of the aligned probabilities and (A4) identify every $\boldsymbol\alpha_l$.

\emph{Recovery of the remaining baseline levels.}
Equation~\eqref{eq:ident-total-difference} implies that the class-specific cumulative total hazard contrasts equal $t\{\rho_{l1}(\mathbf z)-\rho_{g1}(\mathbf z)\}$. Therefore the probabilities of class membership conditional on event-free survival are
\[
\omega_l(t\mid\mathbf x,\mathbf z)
=\frac{\pi_l(\mathbf x)S_l(t\mid\mathbf z)}{S^{\mathrm{mix}}(t\mid\mathbf x,\mathbf z)}
=\frac{\pi_l(\mathbf x)e^{-t\rho_{l1}(\mathbf z)}}
{\sum_{g=1}^L\pi_g(\mathbf x)e^{-t\rho_{g1}(\mathbf z)}}.
\]
These are already identified. Since $\lambda_{kl,r}=\lambda_{kl,1}+h_{0k,r}-h_{0k,1}$, substituting into~\eqref{eq:marginal-hazard} yields, for $t\in(t_{r-1},t_r)$,
\begin{equation}
h_{0k,r}=h_{0k,1}
+\lambda_k^{\mathrm{marg}}(t\mid\mathbf x,\mathbf z)
-\sum_{l=1}^L\omega_l(t\mid\mathbf x,\mathbf z)\lambda_{kl,1}(\mathbf z).
\label{eq:ident-baseline-recovery}
\end{equation}
All quantities on the right are identified. As every interval has positive length and positive censoring support, every remaining baseline level is identified.
\end{proof}

\subsection{Proof of Theorem~\ref{thm:consistency}}
\label{app:consistency}

\begin{proof}
Introduce auxiliary hazards $\lambda_{kl,r}^{\epsilon}(\mathbf z;\boldsymbol\theta)=\max\{\epsilon,\lambda_{kl,r}(\mathbf z;\boldsymbol\theta)\}$ over $\Theta$ and write $\ell_i^{\epsilon}$ for the corresponding log-likelihood contribution, including the auxiliary cumulative hazards. This construction is used only in the proof. For $\boldsymbol\theta\in\Theta_N$ the contributions $\ell_i^{\epsilon}$ and $\ell_i$ agree for $i\le N$, because the hazards agree on every interval with positive exposure and every observed event belongs to such an interval almost surely. By (B2), $\boldsymbol\theta_0\in\Theta_N$.

By (B1) and the affine hazard specification, $\epsilon\le\lambda_{kl,r}^{\epsilon}\le M$ uniformly for some finite $M$. Each class-conditional likelihood contribution, and hence their mixture, lies between $\min(1,\epsilon)e^{-KMt_m}$ and $\max(1,M)$. Thus $\ell_i^{\epsilon}$ is uniformly bounded and continuous in $\boldsymbol\theta$. Since $\Theta_N$ is nonempty and compact, a global maximizer exists. Moreover,
\begin{equation}
\sup_{\boldsymbol\theta\in\Theta}
\left|
\frac{1}{N}\sum_{i=1}^N\ell_i^{\epsilon}(\boldsymbol\theta)
-\mathbb E_{\boldsymbol\theta_0}\{\ell_i^{\epsilon}(\boldsymbol\theta)\}
\right|\xrightarrow{\mathrm{a.s.}}0.
\label{eq:consistency-ulln}
\end{equation}
Indeed, continuity on the compact set implies that the oscillation over parameter pairs at distance at most $\delta$ tends to zero for each record as $\delta\downarrow0$. Its expectation also tends to zero by bounded convergence. The strong law applied to finite $\delta$-nets and their oscillation bounds gives~\eqref{eq:consistency-ulln}. The expected auxiliary log-likelihood is continuous by bounded convergence.

For each $r$, the profiles in the infinite subject sequence with $a_{ir}>0$ are almost surely dense in $\mathcal Z$. To see this, (A1) and finite true hazards give $\Pr(\widetilde T_i>t_{r-1}\mid\mathbf X,\mathbf Z)>0$ almost surely. Therefore each member of a countable open basis having positive covariate probability almost surely contains an exposed profile, by independence. Continuity in $\mathbf z$ then gives, almost surely,
\[
\bigcap_{N\ge1}\Theta_N
=\{\boldsymbol\theta\in\Theta:
\lambda_{kl,r}(\mathbf z;\boldsymbol\theta)\ge\epsilon
\text{ for all }\mathbf z\in\mathcal Z\text{ and }k,l,r\}.
\]
As the $\Theta_N$ are nested closed sets on the increasing sample, every subsequential limit $\boldsymbol\theta_*$ of $\widehat{\boldsymbol\theta}_N$ belongs to this intersection. The original and auxiliary hazards coincide over the whole support at any such vector.

Let $P_{\boldsymbol\theta}$ be the observed-record distribution for a parameter vector in this intersection, holding the true covariate and conditional censoring distributions fixed. Under (A1), those nuisance factors cancel in likelihood ratios. Consequently,
\begin{equation*}
\mathbb E_{\boldsymbol\theta_0}
\{\ell_i^{\epsilon}(\boldsymbol\theta_*)-\ell_i^{\epsilon}(\boldsymbol\theta_0)\}
=-D_{\mathrm{KL}}(P_{\boldsymbol\theta_0}\,\|\,P_{\boldsymbol\theta_*})\le0,
\end{equation*}
where $D_{\mathrm{KL}}$ denotes Kullback--Leibler divergence. Equality holds only when the observed distributions coincide, so Theorem~\ref{thm:identifiability} implies $\boldsymbol\theta_*\in\mathcal E_0$ in the equality case.

Maximality gives $\sum_i\ell_i^{\epsilon}(\widehat{\boldsymbol\theta}_N)\ge\sum_i\ell_i^{\epsilon}(\boldsymbol\theta_0)$. By~\eqref{eq:consistency-ulln} and continuity of the expected auxiliary log-likelihood, every subsequential limit $\boldsymbol\theta_*$ must therefore attain at least the expected value at $\boldsymbol\theta_0$. The divergence inequality forces equality and hence membership in $\mathcal E_0$. Compactness now gives~\eqref{eq:consistency}. Since $\mathcal E_0$ is finite and the corresponding reference-class transformations are continuous, alignment to the true representation gives almost-sure convergence to $\boldsymbol\theta_0$.
\end{proof}

\subsection{Proof of Theorem~\ref{thm:asymptotic-normality}}
\label{app:asymptotic-normality}

\begin{proof}
\emph{Likelihood regularity.}
Since the hazards at members of $\mathcal E_0$ are permutations of those at $\boldsymbol\theta_0$, (B1) and (C1)--(C2) give each member a compact neighborhood in the interior of $\Theta$ on which the hazards are uniformly bounded and uniformly above $\epsilon$. Thus the positivity constraints are inactive and the log-likelihood is twice continuously differentiable there.

In such a neighborhood of $\boldsymbol\theta_0$, the derivatives of order one and two of $\log(\pi_{il}f_{il})$ are bounded by constants times $1+\|\widetilde{\mathbf x}_i\|$ and $1+\|\widetilde{\mathbf x}_i\|^2$, respectively. This follows from the logistic membership model and the affine hazards with bounded event covariates and a strictly positive lower hazard bound. The log-mixture derivatives are the posterior-weighted average of the component scores and, for the Hessian, the weighted average of the component Hessians plus the weighted covariance of the scores. Consequently,
\[
\|\nabla\ell_i(\boldsymbol\theta)\|
\le c_1(1+\|\widetilde{\mathbf x}_i\|),
\qquad
\|\nabla^2\ell_i(\boldsymbol\theta)\|
\le c_2(1+\|\widetilde{\mathbf x}_i\|^2)
\]
for finite $c_1,c_2$. The likelihood ratios $\exp\{\ell_i(\boldsymbol\theta)-\ell_i(\boldsymbol\theta_0)\}$ are uniformly bounded by the same hazard bounds as in the consistency proof. Holding the covariate and censoring distributions fixed, these ratios have expectation one under $\boldsymbol\theta_0$. By (C3) and the derivative bounds, their first and second derivatives have integrable dominating functions. Differentiation under expectation gives the mean-zero score identity and the information equality~\eqref{eq:fisher-information}, including finiteness of $\mathcal I(\boldsymbol\theta_0)$.

\emph{Positive definiteness of the information.}
Suppose that $\mathbf b^\top\mathcal I(\boldsymbol\theta_0)\mathbf b=0$ for a direction $\mathbf b\in\mathbb R^d$, and denote directional derivatives at $\boldsymbol\theta_0$ by dots. Then $\dot\ell_i=0$ almost surely. For an observed cause-$k$ event this derivative equals $\dot f_k/f_k$. The observed event subdensity is positive in every interval interior by (A1) and (C2). Hence $\dot f_k=0$ for almost every joint covariate profile and time, and throughout the interval interiors by continuity. Differentiating $S^{\mathrm{mix}}=1-\sum_k\int_0^t f_k(u)\,du$ gives $\dot S^{\mathrm{mix}}=0$, with differentiation under the integral justified by the finite grid and locally bounded derivatives at each fixed profile.

For $0<t<t_1$ and almost every profile with $\mathbf z\in\mathcal D$, differentiating~\eqref{eq:ident-survival-expansion} yields
\begin{equation}
\sum_{l=1}^L
\{\dot\pi_l(\mathbf x)-t\pi_l(\mathbf x)\dot\rho_{l1}(\mathbf z)\}
e^{-t\rho_{l1}(\mathbf z)}=0,
\label{eq:information-first-interval}
\end{equation}
where undifferentiated quantities are evaluated at $\boldsymbol\theta_0$. The exponential independence established at the beginning of this appendix therefore gives $\dot\pi_l=\dot\rho_{l1}=0$. Differentiation of~\eqref{eq:ident-density-expansion} now gives
\[
\sum_{l=1}^L\pi_l(\mathbf x)\dot\lambda_{kl,1}(\mathbf z)
e^{-t\rho_{l1}(\mathbf z)}=0,
\]
whence $\dot\lambda_{kl,1}=0$ for all $k,l$. By continuity, these affine directional derivatives vanish on $\mathcal Z\cap\mathcal D$. By (A3) and the reference-class constraints, all first-interval baseline and hazard-regression directions are zero. Differentiating the membership log-odds ratios and invoking (A4) likewise gives $\dot{\boldsymbol\alpha}_l=\mathbf 0$.

Since $\dot f_k=\dot S^{\mathrm{mix}}=0$, the marginal hazard derivatives are zero. The class weights $\omega_l$ depend only on the first-interval rates and the membership parameters, so their directional derivatives also vanish. Differentiating~\eqref{eq:ident-baseline-recovery} gives $\dot h_{0k,r}=0$ for every remaining baseline level. Hence $\mathbf b=\mathbf 0$ and the information is positive definite.

\emph{Limiting distribution.}
Theorem~\ref{thm:consistency} and (C1)--(C2) imply that the global estimator is eventually, almost surely, a local maximizer without active constraints in a neighborhood of an element of $\mathcal E_0$. Since relabeling and changing the reference class are invertible transformations that preserve the likelihood, $\widehat{\boldsymbol\theta}_N^{\mathrm{al}}$ satisfies the score equation eventually almost surely and tends to $\boldsymbol\theta_0$. Expanding that equation along the segment from $\boldsymbol\theta_0$ to $\widehat{\boldsymbol\theta}_N^{\mathrm{al}}$ gives
\[
\mathbf 0=N^{-1/2}\nabla\ell_N(\boldsymbol\theta_0)
+H_N\sqrt N(\widehat{\boldsymbol\theta}_N^{\mathrm{al}}-\boldsymbol\theta_0),
\]
where
\[
H_N=\int_0^1 N^{-1}\nabla^2\ell_N
\{\boldsymbol\theta_0+s(\widehat{\boldsymbol\theta}_N^{\mathrm{al}}-\boldsymbol\theta_0)\}
\,ds.
\]
The integrable Hessian envelope under (C3) gives a uniform strong law on the compact neighborhood of $\boldsymbol\theta_0$, by the finite-cover argument used for~\eqref{eq:consistency-ulln}. Continuity of the expected Hessian and consistency then give $H_N\to-\mathcal I(\boldsymbol\theta_0)$ almost surely. The multivariate central limit theorem gives $N^{-1/2}\nabla\ell_N(\boldsymbol\theta_0)\xrightarrow{d}\mathcal N_d(\mathbf 0,\mathcal I(\boldsymbol\theta_0))$. Nonsingularity of the information and Slutsky's theorem establish~\eqref{eq:mle-asymptotic-normality}.
\end{proof}

\bibliographystyle{jasa}      % basic style, author-year citations
\bibliography{mybib}   % name your BibTeX data base

\clearpage

%%%%%%%%%%%%%%%%%%%%%%%%%%%%%%%%%%%%%
%%%%%%%%%%%%%%%%%%%%%%%%%%%%%%%%%%%%%
%%%%%%%%%%%%%%%%%%%%%%%%%%%%%%%%%%%%%

\begin{center}
{\bfseries \huge \noindent Supplementary Materials\\[10pt] \par 
\Large ``Latent-Class Additive Hazards Regression for Competing Risks''\\[5pt] by Nilotpal Sanyal and Paul M. Djangang} 
\end{center}

\setcounter{section}{0}
\section{Supplementary material for the simulation studies}
\label{sec:simulation-supplement}
%\begingroup
\renewcommand{\thetable}{S\arabic{table}}
\providecommand{\theHtable}{}
\renewcommand{\theHtable}{S.\arabic{table}}
\setcounter{table}{0}

The supplementary tables provide condition-specific results for all five simulation studies. The condition identifiers in Table~\ref{tab:s-design} are used throughout to avoid repeating the full simulation settings. For each accuracy table, $R$ denotes the number of data sets contributing estimates or predictions. Bias, mean absolute error (MAE), and root mean squared error (RMSE) are evaluated on the original scale. Parameter-group summaries pool scalar coefficient errors within each group and condition. The pooled standard deviation of estimates in these summaries is descriptive and is not the average of the individual coefficients' Monte Carlo standard deviations. Prediction and bootstrap summaries are reported separately for each scalar target. All accuracy and interval summaries are conditional on the availability of the corresponding fit or bootstrap summary.

% Based on Table1_simulation_design.csv
\begin{table}[h]
\caption{Condition identifiers and number of independently generated data sets per condition. Settings not varied within a study are given in Section~\ref{sec:simulation-studies}.}
\label{tab:s-design}
\centering
\small
\begin{tabular}[t]{llr}
\toprule
Condition & Distinguishing settings & Replications\\
\midrule
1.1 & $n=200$, $c=0.20$, weak separation & 500\\
1.2 & $n=500$, $c=0.20$, weak separation & 500\\
1.3 & $n=1000$, $c=0.20$, weak separation & 500\\
1.4 & $n=200$, $c=0.50$, weak separation & 500\\
1.5 & $n=500$, $c=0.50$, weak separation & 500\\
1.6 & $n=1000$, $c=0.50$, weak separation & 500\\
1.7 & $n=200$, $c=0.20$, strong separation & 500\\
1.8 & $n=500$, $c=0.20$, strong separation & 500\\
1.9 & $n=1000$, $c=0.20$, strong separation & 500\\
1.10 & $n=200$, $c=0.50$, strong separation & 500\\
1.11 & $n=500$, $c=0.50$, strong separation & 500\\
1.12 & $n=1000$, $c=0.50$, strong separation & 500\\
\addlinespace
2.1 & Balanced, weak membership signal & 500\\
2.2 & Imbalanced, weak membership signal & 500\\
2.3 & Balanced, strong membership signal & 500\\
2.4 & Imbalanced, strong membership signal & 500\\
\addlinespace
3.1 & Constant baseline ($M=5$, $m=5$) & 500\\
3.2 & Increasing baseline ($M=5$, $m=5$) & 500\\
3.3 & Decreasing baseline ($M=5$, $m=5$) & 500\\
3.4 & Crossing baseline ($M=5$, $m=5$) & 500\\
3.5 & Smooth baseline ($M=50$, $m=5$) & 300\\
\addlinespace
4.1 & $K=2$, $L=2$, $(p_z,q)=(2,2)$ & 300\\
4.2 & $K=3$, $L=2$, $(p_z,q)=(2,2)$ & 300\\
4.3 & $K=2$, $L=3$, $(p_z,q)=(2,2)$ & 300\\
4.4 & $K=2$, $L=2$, $(p_z,q)=(5,3)$ & 300\\
4.5 & $K=3$, $L=2$, $(p_z,q)=(5,3)$ & 300\\
4.6 & $K=2$, $L=3$, $(p_z,q)=(5,3)$ & 300\\
\addlinespace
5.1 & Regular & 50\\
5.2 & Small sample, weak separation and signal & 50\\
\bottomrule
\end{tabular}
\end{table}

\clearpage

% Based on Table2_parameter_performance.csv
{\small
\begin{longtable}{llrrrrr}
\caption{Parameter-group estimation accuracy by condition. SD denotes the pooled standard deviation of scalar estimates within the group, rather than the mean of parameter-specific Monte Carlo standard deviations. For the smooth-baseline condition, the reference baseline levels are interval averages of the generating baseline.}
\label{tab:s-param}\\
\toprule
Condition & Group & $R$ & Bias & MAE & Pooled SD & RMSE\\
\midrule
\endfirsthead
\toprule
Condition & Group & $R$ & Bias & MAE & Pooled SD & RMSE\\
\midrule
\endhead
\bottomrule
\endfoot
1.1 & $a$ & 498 & 0.0012 & 0.0363 & 0.0417 & 0.0417\\
1.1 & $\alpha$ & 498 & -0.0236 & 1.3381 & 5.7296 & 5.6812\\
1.1 & $\beta$ & 498 & -0.0001 & 0.0088 & 0.0121 & 0.0120\\
1.1 & $\gamma$ & 498 & 0.0006 & 0.0152 & 0.0191 & 0.0192\\
1.1 & $\lambda_0$ & 498 & 0.0051 & 0.0233 & 0.0309 & 0.0297\\
\addlinespace
1.2 & $a$ & 500 & 0.0030 & 0.0328 & 0.0362 & 0.0363\\
1.2 & $\alpha$ & 500 & -0.0604 & 0.3173 & 0.4248 & 0.4064\\
1.2 & $\beta$ & 500 & 0.0001 & 0.0076 & 0.0102 & 0.0101\\
1.2 & $\gamma$ & 500 & -0.0001 & 0.0145 & 0.0180 & 0.0180\\
1.2 & $\lambda_0$ & 500 & 0.0027 & 0.0179 & 0.0243 & 0.0221\\
\addlinespace
1.3 & $a$ & 500 & 0.0049 & 0.0295 & 0.0326 & 0.0330\\
1.3 & $\alpha$ & 500 & -0.0760 & 0.2864 & 0.3084 & 0.3541\\
1.3 & $\beta$ & 500 & 0.0002 & 0.0065 & 0.0086 & 0.0084\\
1.3 & $\gamma$ & 500 & -0.0002 & 0.0130 & 0.0159 & 0.0160\\
1.3 & $\lambda_0$ & 500 & 0.0006 & 0.0150 & 0.0211 & 0.0185\\
\addlinespace
1.4 & $a$ & 495 & 0.0006 & 0.0383 & 0.0435 & 0.0435\\
1.4 & $\alpha$ & 495 & 0.2238 & 2.2234 & 12.6736 & 12.6302\\
1.4 & $\beta$ & 495 & 0.0002 & 0.0088 & 0.0121 & 0.0121\\
1.4 & $\gamma$ & 495 & 0.0004 & 0.0145 & 0.0184 & 0.0184\\
1.4 & $\lambda_0$ & 495 & 0.0061 & 0.0258 & 0.0341 & 0.0331\\
\addlinespace
1.5 & $a$ & 500 & 0.0012 & 0.0337 & 0.0377 & 0.0376\\
1.5 & $\alpha$ & 500 & -0.0283 & 0.3588 & 0.6314 & 0.6025\\
1.5 & $\beta$ & 500 & 0.0003 & 0.0077 & 0.0102 & 0.0101\\
1.5 & $\gamma$ & 500 & 0.0001 & 0.0139 & 0.0173 & 0.0173\\
1.5 & $\lambda_0$ & 500 & 0.0031 & 0.0194 & 0.0260 & 0.0243\\
\addlinespace
1.6 & $a$ & 500 & 0.0027 & 0.0296 & 0.0331 & 0.0331\\
1.6 & $\alpha$ & 500 & -0.0706 & 0.2861 & 0.3014 & 0.3560\\
1.6 & $\beta$ & 500 & $-2.15\times 10^{-05}$ & 0.0068 & 0.0089 & 0.0088\\
1.6 & $\gamma$ & 500 & 0.0002 & 0.0129 & 0.0158 & 0.0159\\
1.6 & $\lambda_0$ & 500 & 0.0017 & 0.0160 & 0.0221 & 0.0197\\
\addlinespace
1.7 & $a$ & 494 & 0.0030 & 0.0334 & 0.0440 & 0.0441\\
1.7 & $\alpha$ & 494 & -0.1060 & 1.6463 & 9.7800 & 9.7443\\
1.7 & $\beta$ & 494 & -0.0004 & 0.0082 & 0.0113 & 0.0113\\
1.7 & $\gamma$ & 494 & 0.0006 & 0.0190 & 0.0238 & 0.0239\\
1.7 & $\lambda_0$ & 494 & 0.0045 & 0.0234 & 0.0316 & 0.0301\\
\addlinespace
1.8 & $a$ & 500 & 0.0073 & 0.0252 & 0.0316 & 0.0325\\
1.8 & $\alpha$ & 500 & -0.0734 & 0.3180 & 0.4900 & 0.4218\\
1.8 & $\beta$ & 500 & 0.0003 & 0.0074 & 0.0095 & 0.0097\\
1.8 & $\gamma$ & 500 & -0.0003 & 0.0182 & 0.0224 & 0.0226\\
1.8 & $\lambda_0$ & 500 & 0.0011 & 0.0152 & 0.0223 & 0.0198\\
\addlinespace
1.9 & $a$ & 500 & 0.0128 & 0.0196 & 0.0205 & 0.0241\\
1.9 & $\alpha$ & 500 & -0.0831 & 0.2603 & 0.3183 & 0.3281\\
1.9 & $\beta$ & 500 & -0.0003 & 0.0063 & 0.0077 & 0.0080\\
1.9 & $\gamma$ & 500 & 0.0005 & 0.0158 & 0.0193 & 0.0197\\
1.9 & $\lambda_0$ & 500 & -0.0028 & 0.0108 & 0.0169 & 0.0137\\
\addlinespace
1.10 & $a$ & 491 & -0.0054 & 0.0381 & 0.0486 & 0.0488\\
1.10 & $\alpha$ & 491 & 0.0852 & 2.5786 & 14.0270 & 13.9746\\
1.10 & $\beta$ & 491 & $-2.89\times 10^{-05}$ & 0.0091 & 0.0126 & 0.0128\\
1.10 & $\gamma$ & 491 & 0.0001 & 0.0185 & 0.0232 & 0.0234\\
1.10 & $\lambda_0$ & 491 & 0.0097 & 0.0287 & 0.0381 & 0.0378\\
\addlinespace
1.11 & $a$ & 500 & 0.0038 & 0.0272 & 0.0349 & 0.0351\\
1.11 & $\alpha$ & 500 & -0.0641 & 0.3403 & 0.5382 & 0.4696\\
1.11 & $\beta$ & 500 & -0.0002 & 0.0076 & 0.0098 & 0.0100\\
1.11 & $\gamma$ & 500 & 0.0005 & 0.0176 & 0.0216 & 0.0219\\
1.11 & $\lambda_0$ & 500 & 0.0028 & 0.0179 & 0.0254 & 0.0234\\
\addlinespace
1.12 & $a$ & 500 & 0.0084 & 0.0208 & 0.0245 & 0.0258\\
1.12 & $\alpha$ & 500 & -0.0678 & 0.2625 & 0.3393 & 0.3331\\
1.12 & $\beta$ & 500 & -0.0001 & 0.0067 & 0.0084 & 0.0085\\
1.12 & $\gamma$ & 500 & 0.0003 & 0.0163 & 0.0198 & 0.0200\\
1.12 & $\lambda_0$ & 500 & -0.0009 & 0.0126 & 0.0192 & 0.0163\\
\addlinespace
2.1 & $a$ & 499 & 0.0041 & 0.0310 & 0.0354 & 0.0356\\
2.1 & $\alpha$ & 499 & -0.0022 & 0.2918 & 0.4206 & 0.3814\\
2.1 & $\beta$ & 499 & 0.0002 & 0.0073 & 0.0096 & 0.0095\\
2.1 & $\gamma$ & 499 & 0.0002 & 0.0151 & 0.0188 & 0.0189\\
2.1 & $\lambda_0$ & 499 & 0.0017 & 0.0174 & 0.0240 & 0.0218\\
\addlinespace
2.2 & $a$ & 500 & 0.0131 & 0.0245 & 0.0255 & 0.0286\\
2.2 & $\alpha$ & 500 & 0.1968 & 0.4542 & 0.4361 & 0.5473\\
2.2 & $\beta$ & 500 & $4.42\times 10^{-05}$ & 0.0063 & 0.0081 & 0.0082\\
2.2 & $\gamma$ & 500 & -0.0002 & 0.0150 & 0.0183 & 0.0185\\
2.2 & $\lambda_0$ & 500 & -0.0055 & 0.0144 & 0.0197 & 0.0177\\
\addlinespace
2.3 & $a$ & 500 & 0.0114 & 0.0299 & 0.0328 & 0.0347\\
2.3 & $\alpha$ & 500 & -0.1556 & 0.4712 & 0.4848 & 0.5846\\
2.3 & $\beta$ & 500 & -0.0001 & 0.0070 & 0.0091 & 0.0091\\
2.3 & $\gamma$ & 500 & 0.0001 & 0.0155 & 0.0193 & 0.0194\\
2.3 & $\lambda_0$ & 500 & -0.0014 & 0.0156 & 0.0221 & 0.0197\\
\addlinespace
2.4 & $a$ & 499 & 0.0114 & 0.0265 & 0.0286 & 0.0307\\
2.4 & $\alpha$ & 499 & 0.1754 & 0.6985 & 0.4764 & 0.7989\\
2.4 & $\beta$ & 499 & $-2.05\times 10^{-05}$ & 0.0064 & 0.0085 & 0.0085\\
2.4 & $\gamma$ & 499 & -0.0002 & 0.0148 & 0.0180 & 0.0181\\
2.4 & $\lambda_0$ & 499 & -0.0044 & 0.0153 & 0.0209 & 0.0188\\
\addlinespace
3.1 & $a$ & 500 & 0.0053 & 0.0313 & 0.0362 & 0.0366\\
3.1 & $\alpha$ & 500 & -0.0642 & 0.3363 & 0.4728 & 0.4338\\
3.1 & $\beta$ & 500 & -0.0008 & 0.0076 & 0.0099 & 0.0100\\
3.1 & $\gamma$ & 500 & 0.0014 & 0.0161 & 0.0196 & 0.0197\\
3.1 & $\lambda_0$ & 500 & 0.0018 & 0.0174 & 0.0244 & 0.0222\\
\addlinespace
3.2 & $a$ & 499 & 0.0045 & 0.0217 & 0.0255 & 0.0259\\
3.2 & $\alpha$ & 499 & -0.0938 & 0.3202 & 0.4359 & 0.4051\\
3.2 & $\beta$ & 499 & $3.76\times 10^{-05}$ & 0.0056 & 0.0072 & 0.0073\\
3.2 & $\gamma$ & 499 & -0.0001 & 0.0118 & 0.0144 & 0.0146\\
3.2 & $\lambda_0$ & 499 & 0.0005 & 0.0144 & 0.0258 & 0.0184\\
\addlinespace
3.3 & $a$ & 499 & 0.0068 & 0.0333 & 0.0377 & 0.0383\\
3.3 & $\alpha$ & 499 & -0.0697 & 0.3157 & 0.4241 & 0.4125\\
3.3 & $\beta$ & 499 & -0.0003 & 0.0064 & 0.0087 & 0.0087\\
3.3 & $\gamma$ & 499 & -0.0004 & 0.0140 & 0.0173 & 0.0174\\
3.3 & $\lambda_0$ & 499 & 0.0012 & 0.0176 & 0.0277 & 0.0224\\
\addlinespace
3.4 & $a$ & 500 & 0.0012 & 0.0289 & 0.0336 & 0.0336\\
3.4 & $\alpha$ & 500 & -0.0607 & 0.3154 & 0.4399 & 0.4077\\
3.4 & $\beta$ & 500 & $-2.27\times 10^{-05}$ & 0.0063 & 0.0084 & 0.0084\\
3.4 & $\gamma$ & 500 & $2.16\times 10^{-05}$ & 0.0124 & 0.0154 & 0.0154\\
3.4 & $\lambda_0$ & 500 & 0.0026 & 0.0165 & 0.0271 & 0.0212\\
\addlinespace
3.5 & $a$ & 300 & 0.0030 & 0.0228 & 0.0268 & 0.0269\\
3.5 & $\alpha$ & 300 & -0.0727 & 0.3222 & 0.4656 & 0.4189\\
3.5 & $\beta$ & 300 & $-3.62\times 10^{-05}$ & 0.0061 & 0.0080 & 0.0079\\
3.5 & $\gamma$ & 300 & 0.0001 & 0.0124 & 0.0152 & 0.0153\\
3.5 & $\lambda_0$ & 300 & 0.0010 & 0.0149 & 0.0247 & 0.0189\\
\addlinespace
4.1 & $a$ & 300 & 0.0063 & 0.0304 & 0.0354 & 0.0359\\
4.1 & $\alpha$ & 300 & -0.0926 & 0.3151 & 0.4472 & 0.3981\\
4.1 & $\beta$ & 300 & 0.0002 & 0.0073 & 0.0097 & 0.0097\\
4.1 & $\gamma$ & 300 & -0.0002 & 0.0155 & 0.0190 & 0.0191\\
4.1 & $\lambda_0$ & 300 & 0.0004 & 0.0170 & 0.0239 & 0.0217\\
\addlinespace
4.2 & $a$ & 299 & 0.0059 & 0.0209 & 0.0249 & 0.0256\\
4.2 & $\alpha$ & 299 & -0.1047 & 0.3558 & 0.4750 & 0.4386\\
4.2 & $\beta$ & 299 & $3.20\times 10^{-05}$ & 0.0050 & 0.0067 & 0.0068\\
4.2 & $\gamma$ & 299 & -0.0001 & 0.0111 & 0.0138 & 0.0139\\
4.2 & $\lambda_0$ & 299 & 0.0011 & 0.0125 & 0.0194 & 0.0162\\
\addlinespace
4.3 & $a$ & 299 & 0.0091 & 0.0278 & 0.0353 & 0.0352\\
4.3 & $\alpha$ & 299 & 0.1258 & 0.4556 & 0.5406 & 0.5737\\
4.3 & $\beta$ & 299 & -0.0002 & 0.0070 & 0.0091 & 0.0092\\
4.3 & $\gamma$ & 299 & 0.0004 & 0.0153 & 0.0193 & 0.0194\\
4.3 & $\lambda_0$ & 299 & -0.0025 & 0.0166 & 0.0227 & 0.0206\\
\addlinespace
4.4 & $a$ & 299 & -0.0005 & 0.0283 & 0.0339 & 0.0339\\
4.4 & $\alpha$ & 299 & -0.0299 & 0.4504 & 0.7019 & 0.6565\\
4.4 & $\beta$ & 299 & 0.0001 & 0.0060 & 0.0082 & 0.0081\\
4.4 & $\gamma$ & 299 & -0.0001 & 0.0107 & 0.0137 & 0.0137\\
4.4 & $\lambda_0$ & 299 & 0.0048 & 0.0171 & 0.0240 & 0.0223\\
\addlinespace
4.5 & $a$ & 300 & 0.0013 & 0.0181 & 0.0222 & 0.0222\\
4.5 & $\alpha$ & 300 & -0.0157 & 0.4915 & 0.8841 & 0.8557\\
4.5 & $\beta$ & 300 & -0.0001 & 0.0038 & 0.0053 & 0.0053\\
4.5 & $\gamma$ & 300 & $3.87\times 10^{-05}$ & 0.0069 & 0.0089 & 0.0089\\
4.5 & $\lambda_0$ & 300 & 0.0030 & 0.0119 & 0.0189 & 0.0155\\
\addlinespace
4.6 & $a$ & 297 & 0.0024 & 0.0221 & 0.0286 & 0.0284\\
4.6 & $\alpha$ & 297 & 0.0992 & 0.7354 & 1.3730 & 1.3286\\
4.6 & $\beta$ & 297 & 0.0002 & 0.0055 & 0.0073 & 0.0073\\
4.6 & $\gamma$ & 297 & -0.0005 & 0.0103 & 0.0135 & 0.0135\\
4.6 & $\lambda_0$ & 297 & 0.0004 & 0.0146 & 0.0211 & 0.0184\\
\addlinespace
5.1 & $a$ & 50 & 0.0124 & 0.0282 & 0.0292 & 0.0315\\
5.1 & $\alpha$ & 50 & -0.0145 & 0.3283 & 0.5405 & 0.4718\\
5.1 & $\beta$ & 50 & 0.0004 & 0.0066 & 0.0085 & 0.0084\\
5.1 & $\gamma$ & 50 & -0.0011 & 0.0143 & 0.0178 & 0.0179\\
5.1 & $\lambda_0$ & 50 & -0.0033 & 0.0164 & 0.0216 & 0.0197\\
\addlinespace
5.2 & $a$ & 49 & 0.0074 & 0.0343 & 0.0387 & 0.0390\\
5.2 & $\alpha$ & 49 & 0.4894 & 2.1604 & 8.1336 & 8.1053\\
5.2 & $\beta$ & 49 & -0.0002 & 0.0076 & 0.0101 & 0.0102\\
5.2 & $\gamma$ & 49 & 0.0006 & 0.0137 & 0.0174 & 0.0174\\
5.2 & $\lambda_0$ & 49 & -0.0006 & 0.0218 & 0.0302 & 0.0282\\
\end{longtable}
}

% Based on Table3_class_recovery.csv
{\small
\begin{longtable}{lrrrrrr}
\caption{Latent-class recovery by condition. Posterior probability and prevalence bias are class-specific. MAP accuracy and entropy are overall measures and are repeated across classes within each condition.}
\label{tab:s-class}\\
\toprule
Condition & Class & $R$ & Posterior prob. & MAP & Entropy & Prev. bias\\
\midrule
\endfirsthead
\toprule
Condition & Class & $R$ & Posterior prob. & MAP & Entropy & Prev. bias\\
\midrule
\endhead
\bottomrule
\endfoot
1.1 & 1 & 498 & 0.5459 & 0.5615 & 0.5106 & 0.0076\\
1.1 & 2 & 498 & 0.5303 & 0.5615 & 0.5106 & -0.0076\\
\addlinespace
1.2 & 1 & 500 & 0.5376 & 0.5515 & 0.6147 & 0.0158\\
1.2 & 2 & 500 & 0.5112 & 0.5515 & 0.6147 & -0.0158\\
\addlinespace
1.3 & 1 & 500 & 0.5289 & 0.5436 & 0.6375 & 0.0107\\
1.3 & 2 & 500 & 0.5079 & 0.5436 & 0.6375 & -0.0107\\
\addlinespace
1.4 & 1 & 495 & 0.5550 & 0.5603 & 0.5093 & 0.0179\\
1.4 & 2 & 495 & 0.5201 & 0.5603 & 0.5093 & -0.0179\\
\addlinespace
1.5 & 1 & 500 & 0.5376 & 0.5550 & 0.6110 & 0.0114\\
1.5 & 2 & 500 & 0.5147 & 0.5550 & 0.6110 & -0.0114\\
\addlinespace
1.6 & 1 & 500 & 0.5218 & 0.5438 & 0.6445 & 0.0040\\
1.6 & 2 & 500 & 0.5119 & 0.5438 & 0.6445 & -0.0040\\
\addlinespace
1.7 & 1 & 494 & 0.5783 & 0.5763 & 0.5065 & 0.0300\\
1.7 & 2 & 494 & 0.5181 & 0.5763 & 0.5065 & -0.0300\\
\addlinespace
1.8 & 1 & 500 & 0.5686 & 0.5797 & 0.5966 & 0.0277\\
1.8 & 2 & 500 & 0.5121 & 0.5797 & 0.5966 & -0.0277\\
\addlinespace
1.9 & 1 & 500 & 0.5596 & 0.5794 & 0.6269 & 0.0260\\
1.9 & 2 & 500 & 0.5086 & 0.5794 & 0.6269 & -0.0260\\
\addlinespace
1.10 & 1 & 491 & 0.5665 & 0.5715 & 0.4961 & 0.0194\\
1.10 & 2 & 491 & 0.5242 & 0.5715 & 0.4961 & -0.0194\\
\addlinespace
1.11 & 1 & 500 & 0.5614 & 0.5749 & 0.6010 & 0.0246\\
1.11 & 2 & 500 & 0.5120 & 0.5749 & 0.6010 & -0.0246\\
\addlinespace
1.12 & 1 & 500 & 0.5532 & 0.5761 & 0.6323 & 0.0213\\
1.12 & 2 & 500 & 0.5100 & 0.5761 & 0.6323 & -0.0213\\
\addlinespace
2.1 & 1 & 499 & 0.5311 & 0.5337 & 0.6120 & 0.0163\\
2.1 & 2 & 499 & 0.4998 & 0.5337 & 0.6120 & -0.0163\\
\addlinespace
2.2 & 1 & 500 & 0.5598 & 0.5780 & 0.6125 & -0.1474\\
2.2 & 2 & 500 & 0.4622 & 0.5780 & 0.6125 & 0.1474\\
\addlinespace
2.3 & 1 & 500 & 0.5777 & 0.5980 & 0.6007 & 0.0274\\
2.3 & 2 & 500 & 0.5229 & 0.5980 & 0.6007 & -0.0274\\
\addlinespace
2.4 & 1 & 499 & 0.5668 & 0.6187 & 0.6067 & -0.1594\\
2.4 & 2 & 499 & 0.5228 & 0.6187 & 0.6067 & 0.1594\\
\addlinespace
3.1 & 1 & 500 & 0.5503 & 0.5587 & 0.6034 & 0.0204\\
3.1 & 2 & 500 & 0.5091 & 0.5587 & 0.6034 & -0.0204\\
\addlinespace
3.2 & 1 & 499 & 0.5547 & 0.5633 & 0.6181 & 0.0247\\
3.2 & 2 & 499 & 0.5039 & 0.5633 & 0.6181 & -0.0247\\
\addlinespace
3.3 & 1 & 499 & 0.5475 & 0.5580 & 0.6155 & 0.0218\\
3.3 & 2 & 499 & 0.5063 & 0.5580 & 0.6155 & -0.0218\\
\addlinespace
3.4 & 1 & 500 & 0.5403 & 0.5592 & 0.6159 & 0.0114\\
3.4 & 2 & 500 & 0.5157 & 0.5592 & 0.6159 & -0.0114\\
\addlinespace
3.5 & 1 & 300 & 0.5509 & 0.5644 & 0.6139 & 0.0195\\
3.5 & 2 & 300 & 0.5094 & 0.5644 & 0.6139 & -0.0195\\
\addlinespace
4.1 & 1 & 300 & 0.5536 & 0.5640 & 0.6065 & 0.0209\\
4.1 & 2 & 300 & 0.5094 & 0.5640 & 0.6065 & -0.0209\\
\addlinespace
4.2 & 1 & 299 & 0.5800 & 0.5625 & 0.5967 & 0.0486\\
4.2 & 2 & 299 & 0.4855 & 0.5625 & 0.5967 & -0.0486\\
\addlinespace
4.3 & 1 & 299 & 0.4077 & 0.4300 & 0.9611 & -0.0717\\
4.3 & 2 & 299 & 0.3587 & 0.4300 & 0.9611 & 0.0083\\
4.3 & 3 & 299 & 0.3198 & 0.4300 & 0.9611 & 0.0633\\
\addlinespace
4.4 & 1 & 299 & 0.5491 & 0.5471 & 0.5563 & 0.0241\\
4.4 & 2 & 299 & 0.5056 & 0.5471 & 0.5563 & -0.0241\\
\addlinespace
4.5 & 1 & 300 & 0.5789 & 0.5466 & 0.5589 & 0.0529\\
4.5 & 2 & 300 & 0.4746 & 0.5466 & 0.5589 & -0.0529\\
\addlinespace
4.6 & 1 & 297 & 0.4129 & 0.4154 & 0.8279 & -0.0769\\
4.6 & 2 & 297 & 0.3653 & 0.4154 & 0.8279 & 0.0117\\
4.6 & 3 & 297 & 0.3189 & 0.4154 & 0.8279 & 0.0651\\
\addlinespace
5.1 & 1 & 50 & 0.5526 & 0.5640 & 0.6001 & 0.0221\\
5.1 & 2 & 50 & 0.5161 & 0.5640 & 0.6001 & -0.0221\\
\addlinespace
5.2 & 1 & 49 & 0.5473 & 0.5383 & 0.4837 & 0.0253\\
5.2 & 2 & 49 & 0.4905 & 0.5383 & 0.4837 & -0.0253\\
\end{longtable}
}

% Based on Table4_model_selection.csv
\begin{table}[h]
\caption{Class-count selection frequencies (percent) by AIC and BIC in Study 2. The generating number of classes is two. $R$ is the number of data sets included in the selection summaries.}
\label{tab:s-selection}
\centering
\small
\begin{tabular}[t]{lrrrrrrr}
\toprule
Condition & $R$ & AIC: 1 & AIC: 2 & AIC: 3 & BIC: 1 & BIC: 2 & BIC: 3\\
\midrule
2.1 & 500 & 99.8 & 0.2 & 0.0 & 100.0 & 0.0 & 0.0\\
2.2 & 500 & 98.6 & 1.2 & 0.2 & 100.0 & 0.0 & 0.0\\
2.3 & 500 & 97.2 & 2.4 & 0.4 & 100.0 & 0.0 & 0.0\\
2.4 & 500 & 99.0 & 1.0 & 0.0 & 100.0 & 0.0 & 0.0\\
\bottomrule
\end{tabular}
\end{table}

% Based on Table5_prediction_performance_shortened.tex
\begin{table}[h]
\caption{Prediction accuracy by simulation condition. MAE and RMSE are averaged over the corresponding causes, classes where applicable, and evaluation times.}
\label{tab:s-pred}
\centering
\begin{tabular}[t]{lrrrrrrrr}
\toprule
\multicolumn{1}{c}{ } & \multicolumn{2}{c}{Class-specific hazard} & \multicolumn{2}{c}{Class-specific CIF} & \multicolumn{2}{c}{Weighted hazard} & \multicolumn{2}{c}{Mixture CIF} \\
\cmidrule(l{3pt}r{3pt}){2-3} \cmidrule(l{3pt}r{3pt}){4-5} \cmidrule(l{3pt}r{3pt}){6-7} \cmidrule(l{3pt}r{3pt}){8-9}
Condition & MAE & RMSE & MAE & RMSE & MAE & RMSE & MAE & RMSE\\
\midrule
1.1 & 0.0243 & 0.0311 & 0.0405 & 0.0489 & 0.0170 & 0.0216 & 0.0201 & 0.0253\\
1.2 & 0.0190 & 0.0233 & 0.0348 & 0.0406 & 0.0108 & 0.0138 & 0.0127 & 0.0159\\
1.3 & 0.0160 & 0.0194 & 0.0310 & 0.0358 & 0.0076 & 0.0095 & 0.0086 & 0.0107\\
1.4 & 0.0275 & 0.0351 & 0.0427 & 0.0519 & 0.0208 & 0.0263 & 0.0232 & 0.0293\\
1.5 & 0.0205 & 0.0255 & 0.0361 & 0.0425 & 0.0129 & 0.0164 & 0.0143 & 0.0177\\
\addlinespace
1.6 & 0.0170 & 0.0207 & 0.0313 & 0.0364 & 0.0093 & 0.0118 & 0.0098 & 0.0122\\
1.7 & 0.0261 & 0.0339 & 0.0374 & 0.0479 & 0.0192 & 0.0245 & 0.0216 & 0.0272\\
1.8 & 0.0181 & 0.0231 & 0.0273 & 0.0347 & 0.0123 & 0.0156 & 0.0130 & 0.0164\\
1.9 & 0.0133 & 0.0167 & 0.0205 & 0.0257 & 0.0088 & 0.0111 & 0.0093 & 0.0115\\
1.10 & 0.0311 & 0.0403 & 0.0429 & 0.0541 & 0.0240 & 0.0310 & 0.0253 & 0.0320\\
\addlinespace
1.11 & 0.0210 & 0.0267 & 0.0299 & 0.0380 & 0.0150 & 0.0191 & 0.0149 & 0.0187\\
1.12 & 0.0151 & 0.0192 & 0.0220 & 0.0278 & 0.0108 & 0.0137 & 0.0106 & 0.0131\\
2.1 & 0.0188 & 0.0233 & 0.0327 & 0.0391 & 0.0114 & 0.0143 & 0.0128 & 0.0161\\
2.2 & 0.0162 & 0.0201 & 0.0276 & 0.0332 & 0.0109 & 0.0140 & 0.0128 & 0.0161\\
2.3 & 0.0183 & 0.0230 & 0.0313 & 0.0377 & 0.0113 & 0.0143 & 0.0127 & 0.0158\\
\addlinespace
2.4 & 0.0168 & 0.0208 & 0.0294 & 0.0351 & 0.0111 & 0.0142 & 0.0130 & 0.0163\\
3.1 & 0.0190 & 0.0239 & 0.0329 & 0.0398 & 0.0112 & 0.0143 & 0.0126 & 0.0157\\
3.2 & 0.0159 & 0.0200 & 0.0253 & 0.0312 & 0.0117 & 0.0147 & 0.0123 & 0.0153\\
3.3 & 0.0196 & 0.0244 & 0.0337 & 0.0405 & 0.0112 & 0.0141 & 0.0133 & 0.0164\\
3.4 & 0.0179 & 0.0223 & 0.0310 & 0.0375 & 0.0110 & 0.0139 & 0.0127 & 0.0158\\
\addlinespace
3.5 & 0.0162 & 0.0202 & 0.0258 & 0.0317 & 0.0115 & 0.0145 & 0.0115 & 0.0145\\
4.1 & 0.0188 & 0.0235 & 0.0321 & 0.0390 & 0.0115 & 0.0144 & 0.0125 & 0.0154\\
4.2 & 0.0144 & 0.0185 & 0.0220 & 0.0275 & 0.0097 & 0.0123 & 0.0108 & 0.0136\\
4.3 & 0.0210 & 0.0267 & 0.0348 & 0.0428 & 0.0121 & 0.0154 & 0.0132 & 0.0166\\
4.4 & 0.0178 & 0.0226 & 0.0303 & 0.0376 & 0.0110 & 0.0140 & 0.0129 & 0.0163\\
\addlinespace
4.5 & 0.0132 & 0.0168 & 0.0203 & 0.0254 & 0.0092 & 0.0116 & 0.0107 & 0.0134\\
4.6 & 0.0175 & 0.0224 & 0.0286 & 0.0360 & 0.0114 & 0.0144 & 0.0140 & 0.0179\\
5.1 & 0.0180 & 0.0221 & 0.0308 & 0.0360 & 0.0119 & 0.0149 & 0.0131 & 0.0170\\
5.2 & 0.0246 & 0.0312 & 0.0394 & 0.0474 & 0.0187 & 0.0237 & 0.0216 & 0.0277\\
\bottomrule
\end{tabular}
\end{table}

\clearpage

% Based on Table6_convergence.csv
{\small
\begin{longtable}{llrrrr}
\caption{Primary fitting diagnostics by condition and candidate model. The number of records includes failed primary fits. Study 5 distinguishes the records with successful primary fits from the separate primary-failure record. The convergence rates for these rows describe primary fits, not bootstrap refits. Mean iterations and log-likelihood are reported when available.}
\label{tab:s-fit}\\
\toprule
Condition & Model or status & Records & Conv. (\%) & Iterations & Log-likelihood\\
\midrule
\endfirsthead
\toprule
Condition & Model or status & Records & Conv. (\%) & Iterations & Log-likelihood\\
\midrule
\endhead
\bottomrule
\endfoot
1.1 & Generating $L$ & 500 & 99.6 & 14.7 & -276.24\\
1.2 & Generating $L$ & 500 & 100.0 & 8.8 & -705.02\\
1.3 & Generating $L$ & 500 & 100.0 & 6.9 & -1414.72\\
1.4 & Generating $L$ & 500 & 99.0 & 15.8 & -208.06\\
1.5 & Generating $L$ & 500 & 100.0 & 9.9 & -532.21\\
1.6 & Generating $L$ & 500 & 100.0 & 7.2 & -1076.94\\
1.7 & Generating $L$ & 500 & 98.8 & 12.6 & -297.75\\
1.8 & Generating $L$ & 500 & 100.0 & 9.6 & -762.69\\
1.9 & Generating $L$ & 500 & 100.0 & 7.3 & -1531.09\\
1.10 & Generating $L$ & 500 & 98.2 & 15.5 & -223.48\\
1.11 & Generating $L$ & 500 & 100.0 & 10.1 & -573.62\\
1.12 & Generating $L$ & 500 & 100.0 & 8.1 & -1153.83\\
\addlinespace
2.1 & $L=1$ & 500 & 100.0 & 2.0 & -726.34\\
2.1 & $L=2$ & 500 & 99.8 & 8.8 & -724.14\\
2.1 & $L=3$ & 500 & 99.8 & 11.9 & -723.41\\
\addlinespace
2.2 & $L=1$ & 500 & 100.0 & 2.0 & -708.88\\
2.2 & $L=2$ & 500 & 100.0 & 8.9 & -706.76\\
2.2 & $L=3$ & 500 & 99.4 & 12.3 & -706.02\\
\addlinespace
2.3 & $L=1$ & 500 & 100.0 & 2.0 & -727.52\\
2.3 & $L=2$ & 500 & 100.0 & 9.4 & -724.90\\
2.3 & $L=3$ & 500 & 100.0 & 13.2 & -723.97\\
\addlinespace
2.4 & $L=1$ & 500 & 100.0 & 2.0 & -709.96\\
2.4 & $L=2$ & 500 & 99.8 & 9.1 & -707.64\\
2.4 & $L=3$ & 500 & 99.8 & 12.6 & -706.67\\
\addlinespace
3.1 & Generating $L$ & 500 & 100.0 & 9.3 & -724.20\\
3.2 & Generating $L$ & 500 & 99.8 & 9.1 & -719.60\\
3.3 & Generating $L$ & 500 & 99.8 & 8.1 & -720.05\\
3.4 & Generating $L$ & 500 & 100.0 & 8.2 & -720.10\\
3.5 & Generating $L$ & 300 & 100.0 & 8.6 & -720.73\\
\addlinespace
4.1 & Generating $L$ & 300 & 100.0 & 9.4 & -721.06\\
4.2 & Generating $L$ & 300 & 99.7 & 8.3 & -831.60\\
4.3 & Generating $L$ & 300 & 99.7 & 11.6 & -743.06\\
4.4 & Generating $L$ & 300 & 99.7 & 13.5 & -720.09\\
4.5 & Generating $L$ & 300 & 100.0 & 10.7 & -823.61\\
4.6 & Generating $L$ & 300 & 99.0 & 23.8 & -734.89\\
\addlinespace
5.1 & Primary fit & 50 & 100.0 & 9.9 & -721.97\\
\addlinespace
5.2 & Primary failure & 1 & 0.0 & -- & --\\
5.2 & Primary fit & 49 & 100.0 & 18.0 & -204.29\\
\end{longtable}
}

% Based on Table7_bootstrap.csv
{\small
\begin{longtable}{llrrrrrrr}
\caption{Target-specific bootstrap calibration in Study 5. $R$ is the number of data sets with available bootstrap summaries. Mean SE is the mean bootstrap standard error, SD is the empirical standard deviation of the corresponding primary estimates among those data sets, ratio is Mean SE/SD, coverage is the empirical percentage coverage of nominal 95\% percentile intervals, width is mean interval width, and refits is the mean number of successful bootstrap refits. The subscript $j$ indexes a covariate component, with $j=0$ for the membership-model intercept. Baseline level $h_{0,k,r}$ refers to cause $k$ and interval $r$. Prediction notation is as in Table~\ref{tab:s-pred}.}
\label{tab:s-bootstrap}\\
\toprule
Condition & Target & $R$ & Mean SE & SD & Ratio & Cov. (\%) & Width & Refits\\
\midrule
\endfirsthead
\toprule
Condition & Target & $R$ & Mean SE & SD & Ratio & Cov. (\%) & Width & Refits\\
\midrule
\endhead
\bottomrule
\endfoot
5.1 & $a_{2}$ & 44 & 0.0127 & 0.0272 & 0.467 & 47.7 & 0.0599 & 75.4\\
5.1 & $\alpha_{2,0}$ & 44 & 0.4658 & 0.2443 & 1.907 & 61.4 & 2.0129 & 75.4\\
5.1 & $\alpha_{2,1}$ & 44 & 1.2569 & 0.5645 & 2.227 & 77.3 & 4.7729 & 75.4\\
5.1 & $\alpha_{2,2}$ & 44 & 1.3247 & 0.5460 & 2.426 & 65.9 & 4.0370 & 75.4\\
5.1 & $\beta_{1,1,1}$ & 44 & 0.0064 & 0.0086 & 0.737 & 93.2 & 0.0273 & 75.4\\
5.1 & $\beta_{1,1,2}$ & 44 & 0.0061 & 0.0110 & 0.555 & 95.5 & 0.0259 & 75.4\\
5.1 & $\beta_{2,1,1}$ & 44 & 0.0044 & 0.0058 & 0.757 & 90.9 & 0.0194 & 75.4\\
5.1 & $\beta_{2,1,2}$ & 44 & 0.0044 & 0.0065 & 0.680 & 93.2 & 0.0189 & 75.4\\
5.1 & $\gamma_{1,2,1}$ & 44 & 0.0119 & 0.0191 & 0.623 & 86.4 & 0.0535 & 75.4\\
5.1 & $\gamma_{1,2,2}$ & 44 & 0.0118 & 0.0223 & 0.531 & 84.1 & 0.0522 & 75.4\\
5.1 & $\gamma_{2,2,1}$ & 44 & 0.0105 & 0.0138 & 0.758 & 100.0 & 0.0459 & 75.4\\
5.1 & $\gamma_{2,2,2}$ & 44 & 0.0103 & 0.0151 & 0.684 & 93.2 & 0.0455 & 75.4\\
5.1 & $h_{0,1,1}$ & 44 & 0.0120 & 0.0183 & 0.655 & 79.5 & 0.0509 & 75.4\\
5.1 & $h_{0,1,2}$ & 44 & 0.0134 & 0.0211 & 0.637 & 77.3 & 0.0566 & 75.4\\
5.1 & $h_{0,1,3}$ & 44 & 0.0145 & 0.0192 & 0.757 & 88.6 & 0.0611 & 75.4\\
5.1 & $h_{0,1,4}$ & 44 & 0.0160 & 0.0214 & 0.748 & 86.4 & 0.0672 & 75.4\\
5.1 & $h_{0,1,5}$ & 44 & 0.0163 & 0.0199 & 0.820 & 86.4 & 0.0675 & 75.4\\
5.1 & $h_{0,2,1}$ & 44 & 0.0108 & 0.0162 & 0.666 & 84.1 & 0.0460 & 75.4\\
5.1 & $h_{0,2,2}$ & 44 & 0.0114 & 0.0168 & 0.677 & 81.8 & 0.0475 & 75.4\\
5.1 & $h_{0,2,3}$ & 44 & 0.0121 & 0.0182 & 0.666 & 88.6 & 0.0503 & 75.4\\
5.1 & $h_{0,2,4}$ & 44 & 0.0128 & 0.0144 & 0.890 & 95.5 & 0.0541 & 75.4\\
5.1 & $h_{0,2,5}$ & 44 & 0.0144 & 0.0213 & 0.673 & 86.4 & 0.0588 & 75.4\\
5.1 & $F_{1,1}(1.25)$ & 44 & 0.0118 & 0.0193 & 0.611 & 75.0 & 0.0501 & 75.4\\
5.1 & $F_{1,1}(2.5)$ & 44 & 0.0179 & 0.0314 & 0.572 & 70.5 & 0.0748 & 75.4\\
5.1 & $F_{1,1}(3.75)$ & 44 & 0.0227 & 0.0398 & 0.571 & 79.5 & 0.0943 & 75.4\\
5.1 & $F_{1,1}(5)$ & 44 & 0.0262 & 0.0440 & 0.596 & 81.8 & 0.1120 & 75.4\\
5.1 & $F_{2,1}(1.25)$ & 44 & 0.0108 & 0.0174 & 0.618 & 84.1 & 0.0461 & 75.4\\
5.1 & $F_{2,1}(2.5)$ & 44 & 0.0161 & 0.0296 & 0.545 & 75.0 & 0.0692 & 75.4\\
5.1 & $F_{2,1}(3.75)$ & 44 & 0.0205 & 0.0358 & 0.571 & 70.5 & 0.0893 & 75.4\\
5.1 & $F_{2,1}(5)$ & 44 & 0.0238 & 0.0427 & 0.558 & 68.2 & 0.1034 & 75.4\\
5.1 & $F_{1,2}(1.25)$ & 44 & 0.0135 & 0.0146 & 0.930 & 86.4 & 0.0589 & 75.4\\
5.1 & $F_{1,2}(2.5)$ & 44 & 0.0197 & 0.0242 & 0.815 & 81.8 & 0.0871 & 75.4\\
5.1 & $F_{1,2}(3.75)$ & 44 & 0.0233 & 0.0339 & 0.687 & 77.3 & 0.1034 & 75.4\\
5.1 & $F_{1,2}(5)$ & 44 & 0.0255 & 0.0398 & 0.642 & 72.7 & 0.1123 & 75.4\\
5.1 & $F_{2,2}(1.25)$ & 44 & 0.0127 & 0.0185 & 0.683 & 72.7 & 0.0546 & 75.4\\
5.1 & $F_{2,2}(2.5)$ & 44 & 0.0192 & 0.0312 & 0.615 & 72.7 & 0.0832 & 75.4\\
5.1 & $F_{2,2}(3.75)$ & 44 & 0.0233 & 0.0418 & 0.559 & 65.9 & 0.1023 & 75.4\\
5.1 & $F_{2,2}(5)$ & 44 & 0.0258 & 0.0492 & 0.525 & 61.4 & 0.1140 & 75.4\\
5.1 & $F^{\mathrm{mix}}_{1}(1.25)$ & 44 & 0.0108 & 0.0092 & 1.180 & 95.5 & 0.0452 & 75.4\\
5.1 & $F^{\mathrm{mix}}_{1}(2.5)$ & 44 & 0.0156 & 0.0132 & 1.177 & 93.2 & 0.0639 & 75.4\\
5.1 & $F^{\mathrm{mix}}_{1}(3.75)$ & 44 & 0.0190 & 0.0196 & 0.970 & 95.5 & 0.0787 & 75.4\\
5.1 & $F^{\mathrm{mix}}_{1}(5)$ & 44 & 0.0217 & 0.0223 & 0.975 & 95.5 & 0.0906 & 75.4\\
5.1 & $F^{\mathrm{mix}}_{2}(1.25)$ & 44 & 0.0095 & 0.0100 & 0.947 & 97.7 & 0.0401 & 75.4\\
5.1 & $F^{\mathrm{mix}}_{2}(2.5)$ & 44 & 0.0137 & 0.0155 & 0.881 & 90.9 & 0.0583 & 75.4\\
5.1 & $F^{\mathrm{mix}}_{2}(3.75)$ & 44 & 0.0167 & 0.0176 & 0.950 & 90.9 & 0.0708 & 75.4\\
5.1 & $F^{\mathrm{mix}}_{2}(5)$ & 44 & 0.0191 & 0.0220 & 0.870 & 86.4 & 0.0811 & 75.4\\
5.1 & $\lambda_{1,1}(1.25)$ & 44 & 0.0134 & 0.0211 & 0.637 & 77.3 & 0.0566 & 75.4\\
5.1 & $\lambda_{1,1}(2.5)$ & 44 & 0.0145 & 0.0192 & 0.757 & 88.6 & 0.0611 & 75.4\\
5.1 & $\lambda_{1,1}(3.75)$ & 44 & 0.0160 & 0.0214 & 0.748 & 86.4 & 0.0672 & 75.4\\
5.1 & $\lambda_{1,1}(5)$ & 44 & 0.0163 & 0.0199 & 0.820 & 86.4 & 0.0675 & 75.4\\
5.1 & $\lambda_{2,1}(1.25)$ & 44 & 0.0114 & 0.0168 & 0.677 & 81.8 & 0.0475 & 75.4\\
5.1 & $\lambda_{2,1}(2.5)$ & 44 & 0.0121 & 0.0182 & 0.666 & 88.6 & 0.0503 & 75.4\\
5.1 & $\lambda_{2,1}(3.75)$ & 44 & 0.0128 & 0.0144 & 0.890 & 95.5 & 0.0541 & 75.4\\
5.1 & $\lambda_{2,1}(5)$ & 44 & 0.0144 & 0.0213 & 0.673 & 86.4 & 0.0588 & 75.4\\
5.1 & $\lambda_{1,2}(1.25)$ & 44 & 0.0158 & 0.0174 & 0.906 & 88.6 & 0.0683 & 75.4\\
5.1 & $\lambda_{1,2}(2.5)$ & 44 & 0.0164 & 0.0233 & 0.706 & 77.3 & 0.0696 & 75.4\\
5.1 & $\lambda_{1,2}(3.75)$ & 44 & 0.0181 & 0.0250 & 0.725 & 72.7 & 0.0772 & 75.4\\
5.1 & $\lambda_{1,2}(5)$ & 44 & 0.0188 & 0.0259 & 0.726 & 84.1 & 0.0786 & 75.4\\
5.1 & $\lambda_{2,2}(1.25)$ & 44 & 0.0141 & 0.0192 & 0.734 & 79.5 & 0.0597 & 75.4\\
5.1 & $\lambda_{2,2}(2.5)$ & 44 & 0.0153 & 0.0185 & 0.828 & 79.5 & 0.0652 & 75.4\\
5.1 & $\lambda_{2,2}(3.75)$ & 44 & 0.0152 & 0.0242 & 0.625 & 75.0 & 0.0645 & 75.4\\
5.1 & $\lambda_{2,2}(5)$ & 44 & 0.0169 & 0.0240 & 0.704 & 75.0 & 0.0709 & 75.4\\
5.1 & $\overline{\lambda}_{1}(1.25)$ & 44 & 0.0128 & 0.0134 & 0.958 & 93.2 & 0.0541 & 75.4\\
5.1 & $\overline{\lambda}_{1}(2.5)$ & 44 & 0.0137 & 0.0161 & 0.849 & 84.1 & 0.0572 & 75.4\\
5.1 & $\overline{\lambda}_{1}(3.75)$ & 44 & 0.0155 & 0.0181 & 0.855 & 95.5 & 0.0653 & 75.4\\
5.1 & $\overline{\lambda}_{1}(5)$ & 44 & 0.0160 & 0.0177 & 0.905 & 93.2 & 0.0656 & 75.4\\
5.1 & $\overline{\lambda}_{2}(1.25)$ & 44 & 0.0108 & 0.0115 & 0.939 & 88.6 & 0.0450 & 75.4\\
5.1 & $\overline{\lambda}_{2}(2.5)$ & 44 & 0.0118 & 0.0119 & 0.995 & 93.2 & 0.0490 & 75.4\\
5.1 & $\overline{\lambda}_{2}(3.75)$ & 44 & 0.0121 & 0.0137 & 0.881 & 93.2 & 0.0510 & 75.4\\
5.1 & $\overline{\lambda}_{2}(5)$ & 44 & 0.0139 & 0.0174 & 0.800 & 90.9 & 0.0575 & 75.4\\
\addlinespace
5.2 & $a_{2}$ & 19 & 0.0209 & 0.0346 & 0.603 & 52.6 & 0.0858 & 26.2\\
5.2 & $\alpha_{2,0}$ & 19 & 13.4324 & 1.4183 & 9.471 & 68.4 & 53.5871 & 26.2\\
5.2 & $\alpha_{2,1}$ & 19 & 16.2461 & 1.2617 & 12.877 & 73.7 & 70.7236 & 26.2\\
5.2 & $\alpha_{2,2}$ & 19 & 20.5534 & 3.4799 & 5.906 & 78.9 & 89.3981 & 26.2\\
5.2 & $\beta_{1,1,1}$ & 19 & 0.0091 & 0.0101 & 0.896 & 84.2 & 0.0356 & 26.2\\
5.2 & $\beta_{1,1,2}$ & 19 & 0.0083 & 0.0098 & 0.847 & 94.7 & 0.0312 & 26.2\\
5.2 & $\beta_{2,1,1}$ & 19 & 0.0048 & 0.0070 & 0.678 & 63.2 & 0.0189 & 26.2\\
5.2 & $\beta_{2,1,2}$ & 19 & 0.0051 & 0.0088 & 0.583 & 52.6 & 0.0190 & 26.2\\
5.2 & $\gamma_{1,2,1}$ & 19 & 0.0144 & 0.0229 & 0.629 & 89.5 & 0.0600 & 26.2\\
5.2 & $\gamma_{1,2,2}$ & 19 & 0.0132 & 0.0137 & 0.961 & 100.0 & 0.0502 & 26.2\\
5.2 & $\gamma_{2,2,1}$ & 19 & 0.0106 & 0.0128 & 0.828 & 84.2 & 0.0431 & 26.2\\
5.2 & $\gamma_{2,2,2}$ & 19 & 0.0118 & 0.0153 & 0.772 & 84.2 & 0.0449 & 26.2\\
5.2 & $h_{0,1,1}$ & 19 & 0.0211 & 0.0223 & 0.944 & 94.7 & 0.0816 & 26.2\\
5.2 & $h_{0,1,2}$ & 19 & 0.0228 & 0.0268 & 0.851 & 94.7 & 0.0859 & 26.2\\
5.2 & $h_{0,1,3}$ & 19 & 0.0247 & 0.0265 & 0.934 & 84.2 & 0.0945 & 26.2\\
5.2 & $h_{0,1,4}$ & 19 & 0.0281 & 0.0179 & 1.567 & 100.0 & 0.1077 & 26.2\\
5.2 & $h_{0,1,5}$ & 19 & 0.0356 & 0.0434 & 0.820 & 94.7 & 0.1307 & 26.2\\
5.2 & $h_{0,2,1}$ & 19 & 0.0159 & 0.0211 & 0.755 & 78.9 & 0.0585 & 26.2\\
5.2 & $h_{0,2,2}$ & 19 & 0.0197 & 0.0217 & 0.911 & 84.2 & 0.0752 & 26.2\\
5.2 & $h_{0,2,3}$ & 19 & 0.0209 & 0.0179 & 1.169 & 100.0 & 0.0798 & 26.2\\
5.2 & $h_{0,2,4}$ & 19 & 0.0242 & 0.0245 & 0.990 & 89.5 & 0.0927 & 26.2\\
5.2 & $h_{0,2,5}$ & 19 & 0.0281 & 0.0276 & 1.019 & 84.2 & 0.1023 & 26.2\\
5.2 & $F_{1,1}(1.25)$ & 19 & 0.0210 & 0.0225 & 0.935 & 89.5 & 0.0807 & 26.2\\
5.2 & $F_{1,1}(2.5)$ & 19 & 0.0329 & 0.0371 & 0.887 & 89.5 & 0.1269 & 26.2\\
5.2 & $F_{1,1}(3.75)$ & 19 & 0.0422 & 0.0400 & 1.057 & 94.7 & 0.1606 & 26.2\\
5.2 & $F_{1,1}(5)$ & 19 & 0.0506 & 0.0485 & 1.042 & 94.7 & 0.1895 & 26.2\\
5.2 & $F_{2,1}(1.25)$ & 19 & 0.0159 & 0.0217 & 0.731 & 78.9 & 0.0597 & 26.2\\
5.2 & $F_{2,1}(2.5)$ & 19 & 0.0269 & 0.0339 & 0.791 & 78.9 & 0.1041 & 26.2\\
5.2 & $F_{2,1}(3.75)$ & 19 & 0.0363 & 0.0438 & 0.829 & 89.5 & 0.1394 & 26.2\\
5.2 & $F_{2,1}(5)$ & 19 & 0.0442 & 0.0569 & 0.777 & 78.9 & 0.1686 & 26.2\\
5.2 & $F_{1,2}(1.25)$ & 19 & 0.0221 & 0.0285 & 0.774 & 63.2 & 0.0834 & 26.2\\
5.2 & $F_{1,2}(2.5)$ & 19 & 0.0326 & 0.0475 & 0.686 & 73.7 & 0.1290 & 26.2\\
5.2 & $F_{1,2}(3.75)$ & 19 & 0.0402 & 0.0604 & 0.666 & 73.7 & 0.1617 & 26.2\\
5.2 & $F_{1,2}(5)$ & 19 & 0.0461 & 0.0641 & 0.720 & 73.7 & 0.1825 & 26.2\\
5.2 & $F_{2,2}(1.25)$ & 19 & 0.0183 & 0.0219 & 0.833 & 84.2 & 0.0722 & 26.2\\
5.2 & $F_{2,2}(2.5)$ & 19 & 0.0304 & 0.0396 & 0.767 & 89.5 & 0.1151 & 26.2\\
5.2 & $F_{2,2}(3.75)$ & 19 & 0.0384 & 0.0497 & 0.773 & 84.2 & 0.1466 & 26.2\\
5.2 & $F_{2,2}(5)$ & 19 & 0.0446 & 0.0563 & 0.791 & 89.5 & 0.1721 & 26.2\\
5.2 & $F^{\mathrm{mix}}_{1}(1.25)$ & 19 & 0.0175 & 0.0193 & 0.904 & 78.9 & 0.0650 & 26.2\\
5.2 & $F^{\mathrm{mix}}_{1}(2.5)$ & 19 & 0.0261 & 0.0297 & 0.879 & 84.2 & 0.0982 & 26.2\\
5.2 & $F^{\mathrm{mix}}_{1}(3.75)$ & 19 & 0.0337 & 0.0313 & 1.076 & 94.7 & 0.1272 & 26.2\\
5.2 & $F^{\mathrm{mix}}_{1}(5)$ & 19 & 0.0422 & 0.0348 & 1.211 & 89.5 & 0.1600 & 26.2\\
5.2 & $F^{\mathrm{mix}}_{2}(1.25)$ & 19 & 0.0154 & 0.0135 & 1.148 & 94.7 & 0.0596 & 26.2\\
5.2 & $F^{\mathrm{mix}}_{2}(2.5)$ & 19 & 0.0249 & 0.0210 & 1.186 & 89.5 & 0.0956 & 26.2\\
5.2 & $F^{\mathrm{mix}}_{2}(3.75)$ & 19 & 0.0330 & 0.0220 & 1.500 & 94.7 & 0.1269 & 26.2\\
5.2 & $F^{\mathrm{mix}}_{2}(5)$ & 19 & 0.0408 & 0.0320 & 1.274 & 89.5 & 0.1564 & 26.2\\
5.2 & $\lambda_{1,1}(1.25)$ & 19 & 0.0228 & 0.0268 & 0.851 & 94.7 & 0.0859 & 26.2\\
5.2 & $\lambda_{1,1}(2.5)$ & 19 & 0.0247 & 0.0265 & 0.934 & 84.2 & 0.0945 & 26.2\\
5.2 & $\lambda_{1,1}(3.75)$ & 19 & 0.0281 & 0.0179 & 1.567 & 100.0 & 0.1077 & 26.2\\
5.2 & $\lambda_{1,1}(5)$ & 19 & 0.0356 & 0.0434 & 0.820 & 94.7 & 0.1307 & 26.2\\
5.2 & $\lambda_{2,1}(1.25)$ & 19 & 0.0197 & 0.0217 & 0.911 & 84.2 & 0.0752 & 26.2\\
5.2 & $\lambda_{2,1}(2.5)$ & 19 & 0.0209 & 0.0179 & 1.169 & 100.0 & 0.0798 & 26.2\\
5.2 & $\lambda_{2,1}(3.75)$ & 19 & 0.0242 & 0.0245 & 0.990 & 89.5 & 0.0927 & 26.2\\
5.2 & $\lambda_{2,1}(5)$ & 19 & 0.0281 & 0.0276 & 1.019 & 84.2 & 0.1023 & 26.2\\
5.2 & $\lambda_{1,2}(1.25)$ & 19 & 0.0244 & 0.0357 & 0.684 & 78.9 & 0.0968 & 26.2\\
5.2 & $\lambda_{1,2}(2.5)$ & 19 & 0.0253 & 0.0251 & 1.010 & 94.7 & 0.0995 & 26.2\\
5.2 & $\lambda_{1,2}(3.75)$ & 19 & 0.0304 & 0.0364 & 0.834 & 84.2 & 0.1117 & 26.2\\
5.2 & $\lambda_{1,2}(5)$ & 19 & 0.0363 & 0.0438 & 0.829 & 68.4 & 0.1381 & 26.2\\
5.2 & $\lambda_{2,2}(1.25)$ & 19 & 0.0228 & 0.0274 & 0.833 & 89.5 & 0.0880 & 26.2\\
5.2 & $\lambda_{2,2}(2.5)$ & 19 & 0.0226 & 0.0258 & 0.875 & 89.5 & 0.0839 & 26.2\\
5.2 & $\lambda_{2,2}(3.75)$ & 19 & 0.0255 & 0.0246 & 1.037 & 78.9 & 0.1012 & 26.2\\
5.2 & $\lambda_{2,2}(5)$ & 19 & 0.0299 & 0.0248 & 1.204 & 89.5 & 0.1098 & 26.2\\
5.2 & $\overline{\lambda}_{1}(1.25)$ & 19 & 0.0199 & 0.0254 & 0.781 & 84.2 & 0.0734 & 26.2\\
5.2 & $\overline{\lambda}_{1}(2.5)$ & 19 & 0.0224 & 0.0194 & 1.153 & 89.5 & 0.0878 & 26.2\\
5.2 & $\overline{\lambda}_{1}(3.75)$ & 19 & 0.0263 & 0.0220 & 1.196 & 89.5 & 0.0985 & 26.2\\
5.2 & $\overline{\lambda}_{1}(5)$ & 19 & 0.0341 & 0.0393 & 0.867 & 94.7 & 0.1283 & 26.2\\
5.2 & $\overline{\lambda}_{2}(1.25)$ & 19 & 0.0184 & 0.0184 & 1.002 & 94.7 & 0.0704 & 26.2\\
5.2 & $\overline{\lambda}_{2}(2.5)$ & 19 & 0.0190 & 0.0154 & 1.237 & 89.5 & 0.0748 & 26.2\\
5.2 & $\overline{\lambda}_{2}(3.75)$ & 19 & 0.0226 & 0.0169 & 1.335 & 94.7 & 0.0852 & 26.2\\
5.2 & $\overline{\lambda}_{2}(5)$ & 19 & 0.0275 & 0.0230 & 1.196 & 94.7 & 0.1032 & 26.2\\
\end{longtable}
}

% Based on Table8_runtime.csv
\begin{table}
\caption{Recorded computational burden. Worker-hours are elapsed hours multiplied by the number of allocated workers, not measured CPU utilization. The fitting-call count is the nominal count recorded by the simulation procedure, including requested primary and bootstrap fits where applicable, and is not a count of successful fits.}
\label{tab:s-runtime}
\centering
\small
\begin{tabular}[t]{rrrrrr}
\toprule
Study & Data sets & Workers & Elapsed h & Worker-h & Fit calls\\
\midrule
1 & 6000 & 39 & 85.9 & 3351.53 & 18,000\\
2 & 2000 & 39 & 89.6 & 3495.26 & 18,000\\
3 & 2300 & 39 & 25.0 & 973.83 & 6,900\\
4 & 1800 & 39 & 77.7 & 3031.21 & 5,400\\
5 & 100 & 39 & 32.9 & 1281.55 & 10,300\\
\bottomrule
\end{tabular}
\end{table}

\end{document}